\documentclass[superscriptaddress,english,floatfix,twocolumn,showpacs,aps,prb,reprint]{revtex4-2}
\usepackage{amsmath}
\usepackage{amssymb} 
\usepackage{multirow}
\usepackage{graphicx}
\usepackage{hyperref}
\hypersetup{colorlinks=true, citecolor=blue, urlcolor=blue, linkcolor=blue, breaklinks=true}
\usepackage{dsfont}
\usepackage{booktabs}
\usepackage{xcolor}
\usepackage{mathtools}
\usepackage[normalem]{ulem}

\begin{document}
\title{Nonlinear optical signatures of topology in two-band Hopf insulators}

\author{Ana-Marija Nedić}
\author{Jiadong Zang}
\affiliation{Department of Physics and Astronomy, University of New Hampshire, Durham, New Hampshire 03824, USA}
\date{\today}

\begin{abstract}
Since both optical response tensors and certain topological invariants, such as the Chern number, are expressed as Brillouin-zone integrals of the same quantum-geometric quantities, the quantization of these invariants can leave characteristic fingerprints in bulk optical responses. The connection is less direct for topological invariants, such as the Hopf invariant, which are gauge invariant but are expressed as Brillouin-zone integrals of gauge-dependent local densities. Here, we systematically investigate the second-order optical responses of two-band Hopf insulators, including linear and circular shift and injection currents and second-harmonic generation (SHG). We find that signatures of topological transitions in the model persist deep into the insulating phases as sharp band-edge peaks in distinct response components. Moreover, we show that certain components of the frequency-integrated second-order optical conductivity tensors approximately track the sign of the Hopf invariant across different topological phases, reflecting the transformation properties of the resonant band-edge response, which dominates over the rest of the contributions. Finally, we discuss the role of the multipolar structure of the Berry curvature of the gap-closing point in the evolution of different nonlinear optical responses across a topological transition. To illustrate this, we construct what is, to our knowledge, the first model of a Berry-quadrupole Hopf transition.
\end{abstract}

\maketitle

\section{Introduction}
\label{sec:intro}

One of the most striking manifestations of band topology is the quantization of physical responses. Such quantization arises when a response coefficient is governed by an integer-valued topological invariant of the electronic bands, in units set by fundamental constants. The paradigmatic example is the Chern number, defined as the integral of the Berry curvature over a closed two-dimensional manifold. In two-dimensional insulators, the Chern number of the occupied bands sets the quantization of the Hall conductance in the quantum Hall~\cite{klitzing_new_1980,thouless_quantized_1982} and quantum anomalous Hall effects~\cite{haldane_model_1988,chang_experimental_2013}, and similarly gives rise to quantized frequency-integrated circular dichroism~\cite{tran_probing_2017, asteria_measuring_2019}. A related quantization occurs in one-dimensional Thouless pumps, where the charge transported per cycle is determined by the Chern number defined over the torus spanned by crystal momentum and the pumping parameter~\cite{thouless_quantization_1983}. In chiral Weyl semimetals, Weyl nodes act as monopoles of Berry curvature, whose Chern numbers, defined on spheres enclosing each node, give rise to a quantized circular photogalvanic effect~\cite{de_juan_quantized_2017}.

Geometric quantities that become gauge-invariant topological invariants under appropriate conditions can also arise from integrals of gauge-dependent forms of the non-Abelian Berry connection $\boldsymbol{\mathcal A}(\mathbf{k})$, a matrix in the space of occupied bands. Examples of such integrals are the Berry-Zak phase $\gamma=\oint dk\,\mathrm{Tr}\,\mathcal{A}$ in one dimension, which determines the electric polarization~\cite{zak_berrys_1989,king-smith_theory_1993}, and the axion angle~\cite{qi_topological_2008,essin_magnetoelectric_2009}
\begin{equation}
\theta = -\frac{1}{4\pi}\int_{\mathrm{BZ}} d^3k\;\mathrm{Tr}\Big[
\boldsymbol{\mathcal A}\cdot(\nabla_{\mathbf k}\times\boldsymbol{\mathcal A})
-\tfrac{2i}{3}\,\boldsymbol{\mathcal A}\cdot(\boldsymbol{\mathcal A}\times\boldsymbol{\mathcal A})\Big],
\label{eq:theta_CS}
\end{equation}
in three dimensions, with the integral defined over the Brillouin zone (BZ) and $\mathrm{Tr}$ denoting the trace over occupied bands. Both $\gamma$ and $\theta$ are defined modulo $2\pi$; for $\theta$, this requires that the Chern numbers vanish on all two-dimensional cuts of the BZ, so that a smooth periodic gauge exists.

In two-band insulators with vanishing Chern numbers, the non-Abelian connection $\boldsymbol{\mathcal A}(\mathbf{k})$ reduces to the Abelian connection $\mathbf{A}(\mathbf{k})$ of the single occupied band, so the cubic term in Eq.~\eqref{eq:theta_CS} drops out and the axion angle becomes $\theta=\pi\chi$, where $\chi$ is the gauge-invariant integer, the Hopf invariant [Eq.~\eqref{eq:chi_CS}]. Geometrically, $\chi$ is encoded in the topology of the Bloch states as the linking number of the preimages of two distinct points on the Bloch sphere~\cite{moore_topological_2008}. In contrast to conventional insulators, where $\theta$ is pinned to $0$ or $\pi$ by time-reversal or a crystalline symmetry~\cite{qi_topological_2008,essin_magnetoelectric_2009}, here the quantization of $\theta$ follows from the two-band structure itself. 
The Hopf topology is termed delicate~\cite{nelson_multicellularity_2021,nelson_delicate_2022,bzdusek_quantum_2026}, as it can be trivialized by adding further bands to the system. While Hopf insulators can arise in two-band models without additional point-group symmetry requirements, the minimal lattice realizations of the two-band Hopf model~\cite{moore_topological_2008,deng_hopf_2013} feature an additional fourfold rotational symmetry and therefore fall into the class of crystalline Hopf insulators~\cite{nelson_delicate_2022}. In the presence of $n$-fold rotational symmetry, two-band insulators can carry additional returning Thouless pump (RTP) invariants~\cite{nelson_delicate_2022}, defined by quantized changes in the Berry--Zak phase along the rotation axis between rotation-invariant lines. The RTP invariants constrain $\chi$ modulo $n$, but can be nontrivial even when $\chi=0$.

\begin{figure}
    \centering
    \includegraphics[width=\linewidth]{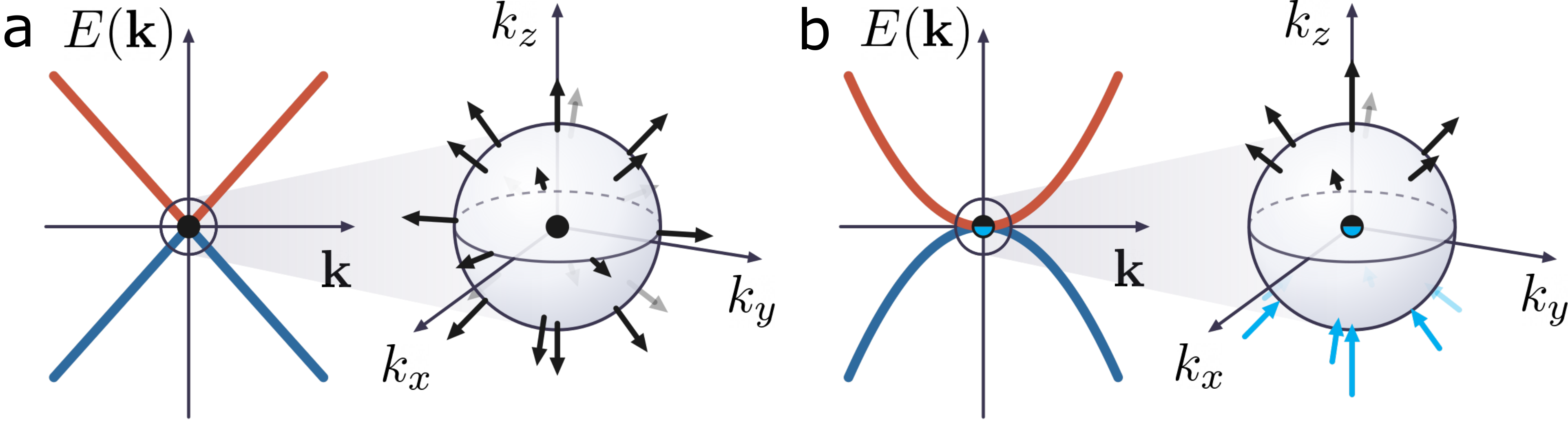}
    \caption{Band dispersion and Berry curvature near (a) a Weyl node, a linear band crossing that acts as a monopole of Berry curvature with nonzero net flux through an enclosing surface, and (b) a Berry-dipole node, a quadratic band touching that acts as a dipole of Berry curvature, with zero net flux but opposite fluxes through the two hemispheres of an enclosing sphere defined by the dipole axis. In the MRW Hopf insulator model [Eq.~\eqref{eq:hopf_map}], the dipole axis is aligned with the fourfold rotation axis $k_z$.}
    \label{fig:Fig1_Weyl_vs_Berrydipole}
\end{figure}

Topological transitions in three-dimensional insulators generically occur via the creation of a pair of Weyl nodes, which act as monopoles of Berry curvature [Fig.~\ref{fig:Fig1_Weyl_vs_Berrydipole}(a)]. A transition can instead proceed through an isolated gap-closing point, in which case the monopole charge must vanish. Such a band crossing, known as a Berry-dipole node, is, to leading order, characterized by a dipolar distribution of Berry curvature. [Fig.~\ref{fig:Fig1_Weyl_vs_Berrydipole}(b)]~\cite{alexandradinata_teleportation_2021,sodemann_quantum_2015}. A Berry-dipole gap closing can be viewed as a point-like dipole of Berry curvature composed of two Weyl points of opposite chirality, whose annihilation is obstructed by an emergent symmetry of the low-energy Hamiltonian at the gap-closing point. On a sphere enclosing a Berry dipole, the Berry fluxes through the two hemispheres separated by the plane perpendicular to the dipole axis [Fig.~\ref{fig:Fig1_Weyl_vs_Berrydipole}(b)] are opposite in sign and quantized in units of $2\pi$, with the overall sign set by the orientation of the dipole moment along this axis~\cite{nelson_delicate_2022}. The rotation-invariant line along which the Berry-dipole axis lies, if it exists, determines which RTP invariants can change across the transition. Berry-dipole transitions are generally fine-tuned: symmetry-allowed perturbations typically split the Berry-dipole gap-closing point into a pair of Weyl points, so the system passes through a Weyl or nodal-line-semimetal phase instead~\cite{nelson_delicate_2022,kim_unconventional_2024}.

Known signatures of Hopf topology include a topological magnetoelectric effect, which reveals only the parity of $\chi$~\cite{zhu_quantized_2021}, and surface bands that can be spectrally disconnected from the bulk yet still carry total Chern number $\chi$~\cite{alexandradinata_teleportation_2021}. Furthermore, weakly doped Hopf insulators have been predicted to exhibit nonlinear Hall effects near Berry-dipole transitions~\cite{zhuang_extrinsic_2023,sodemann_quantum_2015}. Optical responses offer an alternative probe of Hopf topology that is not restricted to the vicinity of Berry-dipole transitions. For example, two-band Hopf insulators have been predicted to exhibit a topologically quantized contribution to optical chirality dichroism~\cite{jankowski_topological_2026}. This effect, however, arises from mixed electric-dipole–magnetic-dipole transitions and thus lies beyond the electric-dipole approximation. It requires accounting for the finite wavelength of light and its coupling to the magnetic field, which typically provide only small corrections to optical responses. Within the electric-dipole approximation, the shift vector underlying the linear shift current has been linked to the RTP invariant~\cite{alexandradinata_quantization_2024}.

\begin{figure*}[t]
    \centering
    \includegraphics[width=\linewidth]{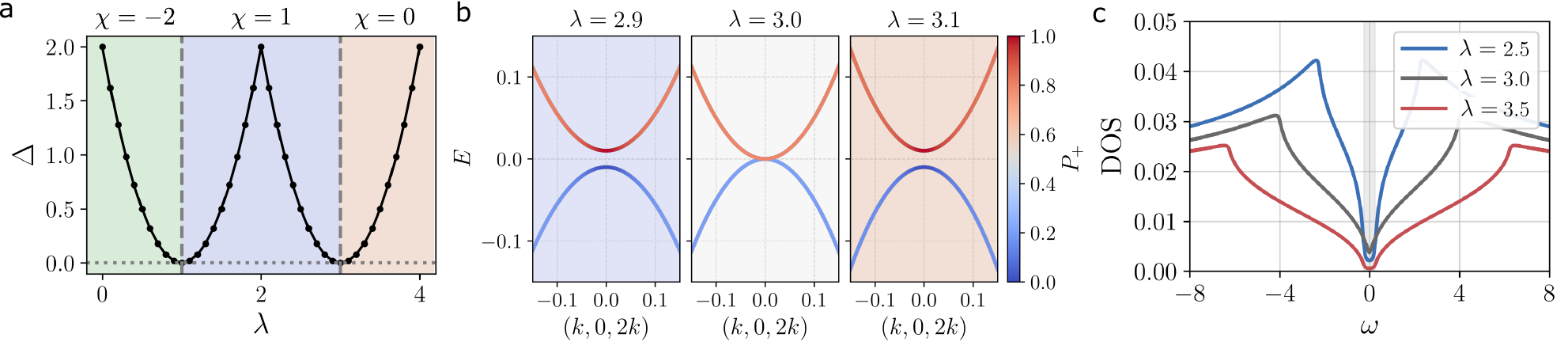}
    \caption{Hopf insulator model given in Eq.~\eqref{eq:hopf_map}: (a) Phase diagram showing the bulk gap $\Delta$ and Hopf invariant $\chi$ as a function of the tuning parameter $\lambda$. Shading colors distinguish regions with different $\chi$. (b)~Absence of band inversion across the Berry-dipole transition, as shown along a representative 1D cut through the BZ around $\Gamma$. The color map $P_+({\mathbf{k}},n) \equiv |\langle u^+_{\Gamma}(\lambda_0) | u^n_{\mathbf{k}}(\lambda) \rangle|^2$ shows the projection of the eigenvectors $|u_\mathbf{k}^n\rangle$ ($n=\pm$) at a given $\lambda$ onto the reference upper-band eigenvector at $\Gamma$ for $\lambda_0=2.9$. The blue (red) shading marks the $\chi=1$ ($\chi=0$) phase, as in (a). (c)~Low-energy density of states (DOS) calculated on a $300^3$ momentum grid using Lorentzian broadening of $0.05$. The narrow gray shaded region denotes the bulk gap $\Delta=0.5$ for the two insulating phases shown ($\lambda=2.5$ and $\lambda=3.5$).}
    \label{fig:Fig2_Hopf_model}
\end{figure*}

In this work, we ask what second-order optical responses can reveal about the topology of two-band Hopf insulators. We show that signatures of Berry-dipole transitions of two-band Hopf insulators persist deep into the insulating phases as sharp band-edge resonances in distinct components of the shift current, injection current, and second-harmonic generation (SHG). Some frequency-integrated responses, although not quantized, approximately track the sign of $\chi$ across the topologically nontrivial phases, reflecting the transformation properties of the dominant band-edge resonances relative to the higher-frequency contributions. We demonstrate that the behavior of these responses across topological transitions is governed by the multipolar structure of the Berry curvature of the gap-closing points. To illustrate this, we also construct what is, to our knowledge, the first model exhibiting a Berry-quadrupole Hopf transition, which changes the Hopf invariant while leaving the returning Thouless pump (RTP) invariants unchanged. We further derive an exact identity relating the circular shift current to the frequency derivative of the linear injection current in two-band insulators in which the two bands span the full Hilbert space. Unlike the equivalence between shift and injection currents established for general band structures, which remains approximate even in the two-band limit~\cite{yahyavi_hidden_2026}, the identity we derive holds exactly in complete two-band models, at all frequencies and for arbitrary band dispersion.

The paper is organized as follows. The two-band Hopf insulator model is introduced in Sec.~\ref{sec:model}. Section~\ref{sec:NLOR} introduces the theoretical framework for calculating second-order optical responses. Numerical results are presented in Sec.~\ref{sec:results}. In Sec.~\ref{sec:discussion}, we discuss our results in the broader context of nonlinear optical signatures of topological transitions, including an explicit example of a Berry-quadrupole Hopf transition. Section~\ref{sec:conclusions} summarizes our findings.

\section{Model}
\label{sec:model}

We consider a three-dimensional two-band insulator model, given by the Hamiltonian
\begin{equation}
\mathcal{H} = \sum_{\mathbf{k}} \Psi_{\mathbf{k}}^\dagger h(\mathbf{k}) \Psi_{\mathbf{k}}, \qquad h(\mathbf{k}) = \mathbf{d}(\mathbf{k})\cdot\boldsymbol{\sigma} + d_0(\mathbf{k})\mathbb{I} \,,
\label{eq:3d_ins}
\end{equation}
where $h(\mathbf{k})$ is a single-particle Bloch Hamiltonian, $\Psi_{\mathbf{k}} = (a_{\mathbf{k}1},a_{\mathbf{k}2})^T$ is a two-component spinor of fermionic annihilation operators associated with the two basis states, $\mathbf{k}$ is the crystal momentum, and $\boldsymbol{\sigma}$ is the vector of Pauli matrices acting in the pseudospin space spanned by these states. The term $d_0(\mathbf{k})$ shifts the band energies without affecting the eigenstates. We therefore set $d_0(\mathbf{k})\equiv0$ in what follows, resulting in a spectrum symmetric about zero energy.

The normalized Bloch vector $\hat{d}(\mathbf{k})=\mathbf{d}(\mathbf{k})/|\mathbf{d}(\mathbf{k})|$ defines a map $T^3\rightarrow S^2$ from the BZ to the Bloch sphere. The vector $\mathbf{d}(\mathbf{k})$ is parameterized as
\begin{equation}
\mathbf{d}(\mathbf{k}) = \eta_{\mathbf{k}}^\dagger \boldsymbol{\sigma} \eta_{\mathbf{k}},
\label{eq:map}
\end{equation}
where $\eta_{\mathbf{k}}=(\eta_1,\eta_2)^T$ is a two-component complex spinor, such that $d_x=2\operatorname{Re}(\eta_1^*\eta_2)$, $d_y=2\operatorname{Im}(\eta_1^*\eta_2)$, $d_z=|\eta_1|^2-|\eta_2|^2$, and the band energies are $\varepsilon^\pm_{\mathbf{k}}=\pm|\mathbf{d}(\mathbf{k})|=\pm|\eta_{\mathbf{k}}|^2$. If the Chern numbers on all two-dimensional cuts of the BZ vanish, the Bloch states admit a smooth and periodic gauge over the entire BZ. In an insulating phase, $\eta_{\mathbf{k}}$ is nonvanishing, and $\eta_{\mathbf{k}}/|\eta_{\mathbf{k}}|$ provides such a gauge explicitly. In what follows, we assume half filling and the zero-temperature limit, so that the lower band is fully occupied and the upper band is empty.

We consider the Moore--Ran--Wen (MRW) Hopf insulator model~\cite{moore_topological_2008,deng_hopf_2013}, given by the map
\begin{equation}
\begin{gathered}
\eta_1=\sin k_x+i\sin k_y \,,
\\
\eta_2=\sin k_z+i(\cos k_x+\cos k_y+\cos k_z-\lambda) \,,
\end{gathered}
\label{eq:hopf_map}
\end{equation}
where $\lambda$ is a tuning parameter, and the effective mass $m=\lambda_c-\lambda$ changes sign at a gap closing $\lambda=\lambda_c$. The topology of this map is characterized by the integer-valued Hopf invariant, which can be expressed as a Chern--Simons integral of the Abelian Berry connection~\cite{moore_topological_2008},
\begin{equation}
\chi = -\frac{1}{4\pi^2} \int_{\mathrm{BZ}}d^3k\, \mathbf{A}_{\mathbf{k}}\cdot [\nabla_{\mathbf{k}}\times\mathbf{A}_{\mathbf{k}}],
\label{eq:chi_CS}
\end{equation}
where $\mathbf{A}_{\mathbf{k}} = i\langle u^-_{\mathbf{k}}| \nabla_{\mathbf{k}} u^-_{\mathbf{k}}\rangle$ is the Berry connection of the occupied band $|u^-_{\mathbf{k}}\rangle$, with $h(\mathbf{k})|u^-_{\mathbf{k}}\rangle = \varepsilon^-_{\mathbf{k}}|u^-_{\mathbf{k}}\rangle$. Although the local Hopf density $\mathbf{A}\cdot(\nabla_{\mathbf{k}}\times\mathbf{A})$ is gauge dependent, a smooth periodic gauge transformation $\mathbf{A}\to\mathbf{A}+\nabla_{\mathbf{k}}\phi$ changes it only by the total divergence $\nabla_{\mathbf{k}}\cdot(\phi\,\nabla_{\mathbf{k}}\times\mathbf{A})$, so that the integral in Eq.~\eqref{eq:chi_CS} is gauge invariant. The integer-valued quantization of $\chi$ follows from its identification, up to a sign, with the winding number of the map $T^3 \rightarrow S^3$ defined by the normalized spinor $\eta_{\mathbf{k}}/|\eta_{\mathbf{k}}|$~\cite{deng_hopf_2013}.
In terms of the real components $\widetilde{\eta}_{\mathbf{k}} = (\operatorname{Re}\eta_1,\operatorname{Im}\eta_1,\operatorname{Re}\eta_2,\operatorname{Im}\eta_2)$, the Hopf invariant is given by~\cite{moore_topological_2008,deng_hopf_2013}
\begin{equation}
\chi=-\frac{1}{12\pi^2} \int_{\mathrm{BZ}} d^3k\,
\varepsilon^{\alpha\beta\gamma\rho}
\varepsilon^{\mu\nu\tau}
\frac{1}{|\widetilde{\eta}_{\mathbf{k}}|^4}
\widetilde{\eta}^\alpha_{\mathbf{k}}
\partial_\mu \widetilde{\eta}^\beta_{\mathbf{k}}
\partial_\nu \widetilde{\eta}^\gamma_{\mathbf{k}}
\partial_\tau \widetilde{\eta}^\rho_{\mathbf{k}} \,,
\label{eq:Hopf_index}
\end{equation}
where $\varepsilon^{\alpha\beta\gamma\rho}$ and $\varepsilon^{\mu\nu\tau}$ are the Levi-Civita symbols.

The phase diagram of the MRW Hopf insulator model is shown in Fig.~\ref{fig:Fig2_Hopf_model}(a). It is symmetric under $\lambda\to-\lambda$, since the Hamiltonian is invariant under the simultaneous transformations $\lambda\to-\lambda$ and $\mathbf{k}\to\mathbf{k}+(\pi,\pi,\pi)$. For positive $\lambda$, the model exhibits two topological phase transitions: at $\lambda_c=3$ between a trivial insulator with $\chi=0$ and a Hopf insulator with $\chi=1$, and at $\lambda_c=1$ between phases with $\chi=1$ and $\chi=-2$. Both transitions occur through Berry-dipole gap closings [Fig.~\ref{fig:Fig1_Weyl_vs_Berrydipole}(b)], with each Berry dipole contributing $\pm1$ to the change in $\chi$. At $\lambda_c=3$, the gap closes at $\Gamma$, giving $|\Delta\chi|=1$, whereas at $\lambda_c=1$ it closes simultaneously at $(\pi,0,0)$, $(0,\pi,0)$, and $(0,0,\pi)$, giving $|\Delta\chi|=3$. The gap minimum switches between these high-symmetry points at $\lambda=2$.

Unlike Dirac-type transitions, where the mass $m=\lambda_c-\lambda$ enters $\mathbf{d}(\mathbf{k})$ linearly so that $\mathbf{d}$ reverses direction, the transitions here occur without band inversion [Fig.~\ref{fig:Fig2_Hopf_model}(b)]. For example, expanding around $\Gamma$ gives $\eta\approx(k_x+ik_y,\,k_z+im)$, and hence $E_\pm=\pm|\eta|^2=\pm(k^2+m^2)$. Thus $\mathbf{d}(\Gamma)=(0,0,-m^2)$ points in the same direction on both sides of the transition ($m>0$ and $m<0$). The same holds at the three gap-closing points of the $\lambda_c=1$ transition. The low-energy density of states (DOS) for several values of $\lambda$ is shown in Fig.~\ref{fig:Fig2_Hopf_model}(c).

\section{Second-order optical responses}
\label{sec:NLOR}

The nonlinear current $\boldsymbol{j}$ generated at second order in the incident electric field $\boldsymbol{E}$ and the growth rate of the dc current due to injection in the absence of relaxation are given by
\begin{equation}
\begin{gathered}
j^{\mu}(\omega_{\rm{tot}}) = \sum_{\alpha\beta}\sigma^{\mu\alpha\beta}(\omega_{\rm{tot}};\omega_1,\omega_2)\, E_{\alpha}(\omega_1)\,E_{\beta}(\omega_2) \,,
\\
\frac{d j^{\mu}(0)}{dt} = \sum_{\alpha\beta}\eta^{\mu\alpha\beta}(0;\omega_1,-\omega_1)\, E_{\alpha}(\omega_1)\,E_{\beta}(-\omega_1) \,,
\end{gathered}
\label{eq:shift-inj-LG}
\end{equation}
respectively, where $\omega_{\rm{tot}}=\omega_1+\omega_2$. The second-order optical responses we consider are the shift current, the injection current, and second-harmonic generation (SHG), with explicit expressions for the response tensors given in Appendix~\ref{App:NLOR_expressions}.

Photocurrent generation, described by the dc current $j^{\mu}(0)$, is inherently a nonlinear process, and in noncentrosymmetric crystals the leading dc contribution arises at second order in the incident electric field. For monochromatic light of frequency $\omega$, the second-order dc current $j^{\mu}(0)$ is obtained by setting $\omega_1=-\omega_2=\omega$ in Eq.~\eqref{eq:shift-inj-LG}. We restrict our analysis to resonant interband excitation of electron--hole pairs, the only mechanism typically retained in independent-particle treatments of the bulk photovoltaic effect~\cite{sipe_second-order_2000,sturman_photovoltaic_2021}, and neglect, e.g., ballistic, phonon-assisted, and excitonic contributions. In this case, $\sigma^{\mu\alpha\beta}(0;\omega,-\omega)$ describes the shift current and $\eta^{\mu\alpha\beta}(0;\omega,-\omega)$ the injection current. Since the current and the fields are real, intrinsic permutation symmetry gives $\sigma^{\mu\alpha\beta}(0;\omega,-\omega)=[\sigma^{\mu\beta\alpha}(0;\omega,-\omega)]^*$, and likewise for $\eta^{\mu\alpha\beta}$. Hence the parts symmetric in $\alpha\beta$, $\overline{\sigma}^{\mu\alpha\beta}$ and $\overline{\eta}^{\mu\alpha\beta}$, are real, and the antisymmetric parts, $\widetilde{\sigma}^{\mu\alpha\beta}$ and $\widetilde{\eta}^{\mu\alpha\beta}$, are imaginary. With $E_\alpha(\omega)E_\beta(-\omega)=E_\alpha E_\beta^{*}$, linearly polarized light probes the symmetric parts, whereas the response that changes sign upon reversing the helicity of circularly polarized light probes the antisymmetric parts. These are referred to as the linear and circular shift and injection currents, respectively. For SHG ($\omega_1=\omega_2=\omega$), intrinsic permutation symmetry makes $\sigma^{\mu\alpha\beta}(2\omega;\omega,\omega)$ symmetric in $\alpha\beta$, so that the full tensor can be determined using linearly polarized light alone. The SHG tensor is generally complex, with its real and imaginary parts related by causality through generalized Kramers--Kronig relations. No analogous general relation connects the symmetric and antisymmetric parts of the dc response tensors.

For general band structures in the clean limit, the circular (linear) shift current has been shown to contain a contribution fixed by the linear (circular) injection current, so that the two responses become effectively equivalent only approximately, for nearly linear dispersion and at low photon energies~\cite{yahyavi_hidden_2026}. Here we show that in two-band insulators in which the two bands span the full Hilbert space, a related exact identity holds: at every frequency, and without any assumption on the band dispersion, the circular shift current is the frequency derivative of the linear injection current [Eq.~\eqref{eq:circular_shift_injection}; see Appendix~\ref{App_subsec:integrated_circular_shift} for the derivation], which we also verify numerically for the Hopf insulator model.

The allowed second-order optical responses depend strongly on the underlying symmetries. Inversion symmetry forbids all second-order optical responses within the electric-dipole approximation, while time-reversal symmetry allows only the linear shift and circular injection currents~\cite{sipe_second-order_2000}. When inversion and time-reversal symmetries are individually broken but their combination $\mathcal{PT}$ is preserved, only the circular shift and linear injection currents are allowed. The MRW Hopf model [Eq.~\eqref{eq:hopf_map}] breaks all three symmetries, $\mathcal{P}$, $\mathcal{T}$, and $\mathcal{PT}$, allowing both linear and circular contributions to the shift and injection currents. Its remaining symmetries include the fourfold rotation $C_{4z}$ and the antiunitary mirror symmetries $M_x\mathcal{T}$ and $M_y\mathcal{T}$.

\subsection{Gauge choice and position operator in tight-binding models}
\label{sec:gauges}

Nonlinear optical responses can be formulated in two gauges: the length gauge (LG)~\cite{aversa_nonlinear_1995,sipe_second-order_2000,ibanez-azpiroz_ab_2018}, in which the external electric field couples to the position operator through the electric-dipole interaction $-e\mathbf{E}\cdot\hat{r}$ ($e<0$ being the electron charge), and the velocity gauge (VG)~\cite{ventura_gauge_2017,parker_diagrammatic_2019}, in which the coupling enters through the vector potential via the Peierls substitution $h(\mathbf{k}) \to h(\mathbf{k}-e\mathbf{A}/\hbar)$. Although the two formulations are equivalent in principle, they can yield different results when a multiband system is truncated to a subset of bands, a problem particularly pronounced in effective two-band descriptions~\cite{taghizadeh_linear_2017}. In complete models, where the bands span the full Hilbert space, calculations in the two gauges are equivalent (Appendix~\ref{App:two-bands_no-truncation}), provided that (i) the interband matrix elements of $\partial_a\partial_b h(\mathbf{k})$ are retained in the generalized derivative in the LG~\cite{cook_design_2017}, and (ii) the Peierls substitution is expanded to the required order in $\mathbf{A}$ in both the Hamiltonian and the current operator in the VG~\cite{parker_diagrammatic_2019,ahmad_length--velocity_2026}. As a consistency check, we verify that the linear shift and injection currents calculated for our model agree between the LG and VG~(Appendix~\ref{App:Gauge_equivalence}).

Even when all bands are retained, the calculation of optical responses in tight-binding models depends on how the position operator is represented. In both gauge formulations, we adopt the diagonal tight-binding approximation (TBA)~\cite{ibanez-azpiroz_ab_2018}, in which the position operator is diagonal in the basis of localized orbitals, $\langle \mathbf{R}\alpha | \hat{\mathbf r} | \mathbf{R}'\beta \rangle = (\mathbf{R}+\boldsymbol{\tau}_\alpha)\, \delta_{\mathbf{R}\mathbf{R}'}\delta_{\alpha\beta}.$ Here, \(\mathbf R\) labels the unit cell, while \(\alpha\) and \(\beta\) label the orbitals within a unit cell, whose intracell positions are denoted by \(\boldsymbol{\tau}_\alpha\) and \(\boldsymbol{\tau}_\beta\), respectively. Within this approximation, off-diagonal position matrix elements between distinct localized orbitals are neglected. These off-diagonal elements can be important for quantitative predictions of optical responses in materials~\cite{ibanez-azpiroz_assessing_2022}. Here we assume both orbitals to occupy the same site, so that the optical matrix elements are determined solely by the Bloch-eigenvector geometry. This choice is also directly relevant to the most promising platforms for realizing two-band Hopf insulators, i.e., engineered two-level systems in which control parameters take the role of crystal momentum (see Sec.~\ref{sec:outlook}), where no additional position matrix elements arise and the diagonal-TBA expressions become exact.

\subsection{Hopf invariant as the helicity of the interband transition dipole}
\label{sec:hopf-dipole}

The Hopf invariant [Eq.~\eqref{eq:chi_CS}] is, in general, a property of the occupied bands alone. In a two-band model, in particular, the unoccupied state is determined by the occupied state up to a phase, which, as shown in Appendix~\ref{App_subsec:Hopf_helicity}, has the consequence that the Hopf invariant can be expressed entirely in terms of the interband transition dipole $\mathbf r_{\mathbf k}=i\langle u^+_{\mathbf k}|\nabla_{\mathbf k}u^-_{\mathbf k}\rangle$ as
\begin{equation}
  \chi = -\frac{1}{8\pi^2}\int_{\mathrm{BZ}}d^3k\;
  \mathbf r^{*}_{\mathbf k}\cdot
  (\nabla_{\mathbf k}\times\mathbf r_{\mathbf k}) \,.
  \label{eq:chi_dipole_main}
\end{equation}
Up to a prefactor, $\chi$ is thus the helicity of the interband transition dipole in momentum space. This reformulation is particularly relevant here because it expresses the Hopf invariant directly in terms of a quantum-geometric quantity, the interband transition dipole, which is the basic building block of optical response tensors~\cite{ahn_riemannian_2022}. Like the Chern--Simons density, however, the helicity density in Eq.~\eqref{eq:chi_dipole_main} is gauge dependent: a phase change $\mathbf r_{\mathbf k}\to e^{i\alpha_{\mathbf k}}\mathbf r_{\mathbf k}$ shifts it by $-\nabla_{\mathbf k}\alpha_{\mathbf k}\cdot\boldsymbol\Omega_{\mathbf k}$, where $\boldsymbol\Omega_{\mathbf k}=\nabla_{\mathbf k}\times\mathbf A^{--}_{\mathbf k}$ is the Berry curvature of the occupied band. Its BZ integral is nevertheless gauge invariant when the Chern numbers on all 2D cuts of the BZ vanish.

The quantum geometric interpretation of Eq.~\eqref{eq:chi_dipole_main} becomes apparent upon decomposing the momentum derivative of the Bloch state. For the choice of gauge given in Eq.~\eqref{eq:eigenstates},
\begin{equation}
  \nabla_{\mathbf k}|u^+_{\mathbf k}\rangle
  =-\tfrac{i}{2}\,\boldsymbol l_{\mathbf k}|u^+_{\mathbf k}\rangle
  -i\,\mathbf r^*_{\mathbf k}|u^-_{\mathbf k}\rangle \,,
  \label{eq:curl_dipole2_main}
\end{equation}
where $\boldsymbol l_{\mathbf k}=\mathbf A^{++}_{\mathbf k}-\mathbf A^{--}_{\mathbf k}$ is the difference of the intraband Berry connections. The first term, governed by the intraband Berry connection, describes motion along the fiber of the Hopf fibration and changes only the phase of the spinor $|u^+_{\mathbf k}\rangle=\eta_{\mathbf k}/|\eta_{\mathbf k}|$, leaving $\hat{d}(\mathbf k)$ unchanged. The second, governed by the interband transition dipole, describes motion perpendicular to the fiber, changing the Bloch vector $\hat{d}(\mathbf k)$ on the base of the fibration (the Bloch sphere), consistent with the more general geometric interpretation of transition dipoles as tangent vectors developed in Ref.~\cite{ahn_riemannian_2022}.

\begin{figure}[t]
    \centering
    \includegraphics[width=\linewidth]{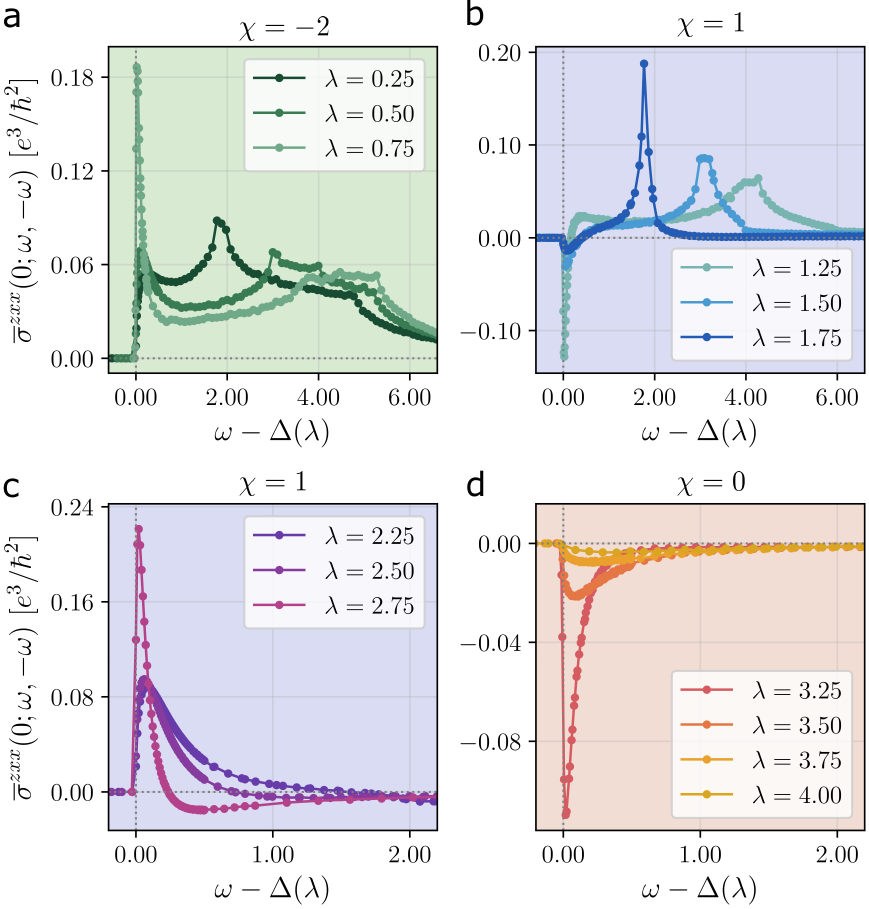}
    \caption{Frequency-resolved $zxx$ component of the linear shift current, $\overline{\sigma}^{zxx}(0;\omega,-\omega)$, for several values of the tuning parameter $\lambda$. The horizontal axis shows the photon frequency measured relative to the bulk gap, $\omega-\Delta(\lambda)$ (in units with $\hbar=1$). The spectra exhibit four qualitatively distinct profiles across the parameter regimes: (a) $0<\lambda<1$ ($\chi=-2$), (b) $1<\lambda<2$ ($\chi=1$), (c) $2<\lambda<3$ ($\chi=1$), and (d) $\lambda>3$ ($\chi=0$). Shading colors distinguish regions with different Hopf invariants $\chi$, as in Fig.~\ref{fig:Fig2_Hopf_model}(a).}
    \label{fig:Fig3_linear_shift_zxx}
\end{figure}

The representation of $\chi$ as a helicity of the interband transition dipole provides intuition for searching for signatures of Hopf topology in the helicity-dependent circular shift current $\widetilde{\sigma}^{\mu\alpha\beta}(0;\omega,-\omega)$: it is governed by the part of the Hermitian connection antisymmetric in the polarization indices~\cite{ahn_riemannian_2022}, and is built from the same transition dipole and its momentum derivatives that enter Eq.~\eqref{eq:chi_dipole_main}. In four-band $\mathcal{PT}$-symmetric real Hopf insulators that carry two independent Hopf invariants, the frequency-integrated cyclic sum of $\widetilde{\sigma}^{\mu\alpha\beta}$ has been shown to yield a quantized contribution proportional to the sum of the two invariants~\cite{jankowski_quantized_2024,jankowski_probing_2025}. This quantization is rooted in the interband torsion of the Hermitian connection, which arises from virtual transitions involving a third band~\cite{ahn_riemannian_2022,jankowski_quantized_2024,bzdusek_quantum_2026}. In two-band models, the cyclic sum of the torsion components decomposes into the helicity density and the intraband term $\boldsymbol l_{\mathbf k}\cdot\boldsymbol\Omega_{\mathbf k}$. Since the torsion vanishes identically when the two bands span the full Hilbert space, these two contributions cancel pointwise, and the cyclic sum of the circular shift-current components vanishes at every frequency (Appendix~\ref{App_subsec:Hopf_torsion}). Although every component of the interband torsion vanishes, the individual components $\widetilde{\sigma}^{\mu\alpha\beta}$ are nevertheless not constrained by it and are generally nonzero at a given frequency, as we show numerically in Sec.~\ref{sec:circ_shift}.

\section{Numerical results}
\label{sec:results}

We now examine how the linear and circular shift and injection currents, as well as second-harmonic generation (SHG), evolve across the phase diagram of the two-band Hopf insulator model [Fig.~\ref{fig:Fig2_Hopf_model}(a)]. For completeness, the corresponding response tensors, applicable to general complete two-band systems within the diagonal TBA, are given in Appendix~\ref{App:NLOR_expressions}. Details of the numerical implementation are given in Appendix~\ref{App_subsec:numerical_methods}.

\subsection{Linear shift current}

We first consider the shift current induced by linearly polarized light, described by the real, $\alpha\beta$-symmetric part $\overline{\sigma}^{\mu\alpha\beta}(0;\omega,-\omega)$ of the shift-current tensor. The symmetries of our model allow three independent nonvanishing components: $zzz$, $xxz$, and $zxx$. Fig.~\ref{fig:Fig3_linear_shift_zxx} shows the frequency-resolved $zxx$ component, while the other two components exhibit qualitatively similar behavior and are given in Appendix~\ref{App:Additional_numerical} (Fig.~\ref{fig:FigApp4_shift}). The shift current in insulators vanishes for photon energies below the bulk band gap~\cite{sipe_second-order_2000}, and we plot the spectra as a function of frequency measured relative to the gap, $\omega-\Delta(\lambda)$, in units with $\hbar=1$.

As $\lambda$ varies, the $zxx$ component exhibits four qualitatively distinct spectral profiles, corresponding to the regimes separated by the Berry-dipole transitions at $\lambda_c=1$ and $\lambda_c=3$ and by the change in the location of the band minima at $\lambda=2$ (see Sec.~\ref{sec:model}). The most prominent feature is the sharp band-edge peak, which reverses sign across each Berry-dipole transition and grows in magnitude as the transition is approached. In contrast, the apparent sign reversal at $\lambda=2$ results from a continuous evolution of the spectrum [panels (b--c)]: the negative peak vanishes as $\lambda\to2^-$, while the positive peak approaches the band edge as $\lambda\to2^+$. Consistently, the frequency-integrated responses, discussed below, evolve smoothly across $\lambda=2$ for all components [Fig.~\ref{fig:Fig5_integrated_shift_injection}(a)].

Fig.~\ref{fig:Fig5_integrated_shift_injection}(a) shows the frequency-integrated linear shift-current response for the $zzz$, $xxz$, and $zxx$ components. The integrated $zzz$ component is discontinuous across each Berry-dipole transition, whereas the $xxz$ and $zxx$ components evolve continuously; this distinction is explained in Sec.~\ref{sec:injection} by the scaling analysis of the band-edge response. Moreover, although the $xxz$ and $zxx$ components exhibit distinct frequency-resolved spectra (Fig.~\ref{fig:FigApp4_shift}), their integrated responses coincide throughout the phase diagram. As we show in Appendix~\ref{App_subsec:integrated_linear_shift}, this equality follows from the fact that the frequency-integrated response, $\int_0^\infty d\omega\,\overline{\sigma}^{\mu\alpha\beta}(0;\omega,-\omega)$, is symmetric under all permutations of its three indices, whereas the frequency-resolved response is generally symmetric only under $\alpha\leftrightarrow\beta$. This identity holds for any insulating two-band tight-binding Hamiltonian with both orbitals at the same intracell position within the diagonal TBA.

\begin{figure}[t]
    \centering
    \includegraphics[width=\linewidth]{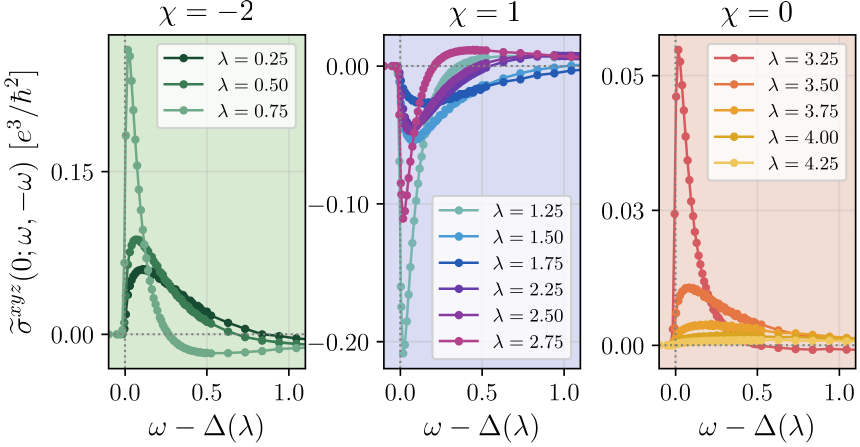}
    \caption{Frequency-resolved $xyz$ component of the circular shift current, $\widetilde{\sigma}^{xyz}(0;\omega,-\omega)$, for several values of $\lambda$. The horizontal axis shows the frequency measured relative to the bulk gap, $\omega-\Delta(\lambda)$. The spectra exhibit characteristic band-edge features in the three parameter regimes: (a) $0<\lambda<1$, (b) $1<\lambda<3$, and (c) $\lambda>3$. The spectra over an extended frequency range are shown in Fig.~\ref{fig:FigApp5_circ_shift}. }
    \label{fig:Fig4_circ_shift_current_xyz}
\end{figure}

Deep in the trivial phase, as $\lambda\to\infty$, the model approaches the atomic insulator limit and the shift current vanishes, with all frequency-integrated linear shift-current components decaying as $\lambda^{-4}$, as follows from the power-counting analysis in Appendix~\ref{App_subsec:Power-counting}.

\subsection{Circular (gyration) shift current}
\label{sec:circ_shift}

\begin{figure*}[t]
    \centering        \includegraphics[width=\linewidth]{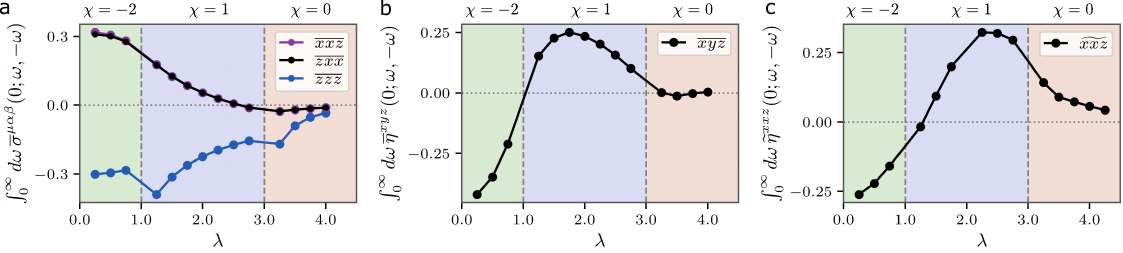}
    \caption{Frequency-integrated shift and injection currents as a function of $\lambda$. Shown are the components of (a) the linear shift current, $\overline{\sigma}^{\mu\alpha\beta}(0;\omega,-\omega)$, with $\mu\alpha\beta=xxz,zxx,zzz$; (b) the linear injection current, $\overline{\eta}^{xyz}(0;\omega,-\omega)$; and (c) the circular injection current, $\widetilde{\eta}^{xxz}(0;\omega,-\omega)$. The dashed lines mark the gap-closing points at $\lambda_c=1$ and $\lambda_c=3$, separating phases with distinct Hopf invariants: $\chi=-2$ (green), $\chi=1$ (blue), and $\chi=0$ (red).}
\label{fig:Fig5_integrated_shift_injection}
\end{figure*}

We now turn to the helicity-dependent shift current, also known as the gyration current, described by the purely imaginary, $\alpha\beta$-antisymmetric part $\widetilde{\sigma}^{\mu\alpha\beta}(0;\omega,-\omega)$ of the shift-current tensor. The symmetries of our model, together with the vanishing of the interband torsion, leave only one independent nonvanishing component, $xyz$.

As shown in Fig.~\ref{fig:Fig4_circ_shift_current_xyz}, the circular shift current exhibits sharp band-edge features whose signs reverse across the Berry-dipole transitions. Upon frequency integration, furthermore, one obtains (Appendix~\ref{App_subsec:integrated_circular_shift})
\begin{equation}
\int_0^\infty d\omega\,\widetilde{\sigma}^{\mu\alpha\beta}(0;\omega,-\omega)=0\,
\label{eq:circular_shift_sum_rule} \,,
\end{equation}
which holds for each tensor component $\mu \alpha \beta$. In other words, the spectral weight of the sharp band-edge features observed in Fig.~\ref{fig:Fig4_circ_shift_current_xyz} is exactly compensated by contributions of opposite sign at other frequencies, as we also confirm numerically.

More generally, in Appendix~\ref{App_subsec:integrated_circular_shift} we derive an exact relation between the frequency-resolved circular shift and linear injection currents in two-band insulators in which the two bands span the full Hilbert space,
\begin{equation}
\widetilde{\sigma}^{\mu\alpha\beta}(0;\omega,-\omega)
=-\frac{i}{2}\,\frac{\partial}{\partial \omega}\big(\overline{\eta}^{\beta\alpha\mu}-\overline{\eta}^{\alpha\beta\mu}\big)\,,
\label{eq:circular_shift_injection}
\end{equation}
where both injection tensors are evaluated at $(0;\omega,-\omega)$. For the symmetries of our Hopf model, this relation reduces to
\begin{equation}
\widetilde{\sigma}^{xyz}(0;\omega,-\omega)
=-\frac{i}{2}\frac{\partial\overline{\eta}^{xyz}(0;\omega,-\omega)}{\partial\omega}\,.
\label{eq:circular_shift_injection_MRW}
\end{equation}
This relation is also confirmed numerically. Thus, the signatures of the Berry-dipole transitions in the circular shift current are already encoded in the linear injection current, discussed next.

\subsection{Linear and circular injection currents}
\label{sec:injection}

\begin{figure*}[t]
    \centering
    \includegraphics[width=\linewidth]{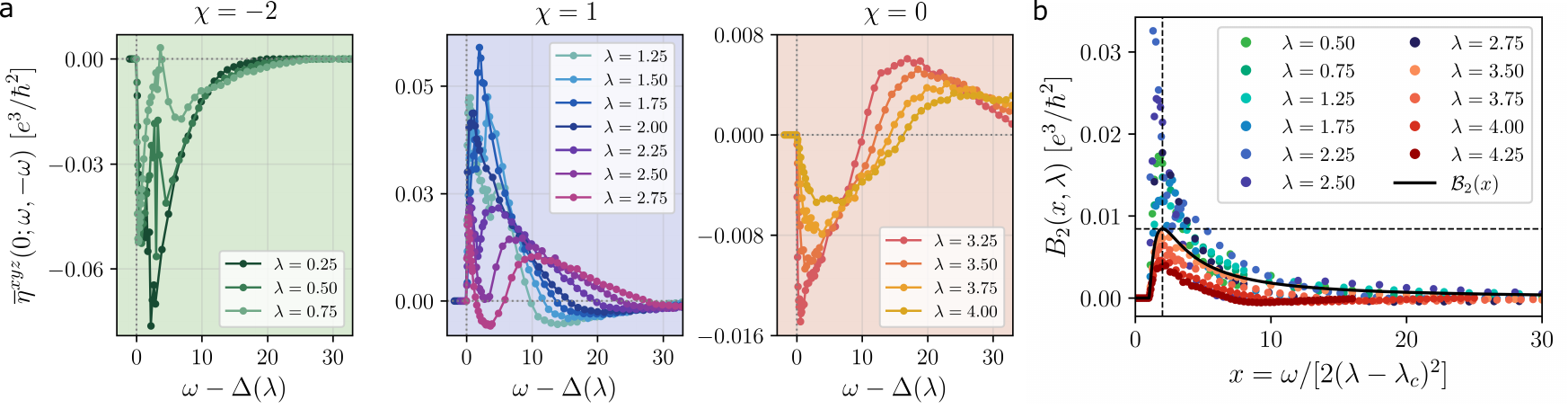}
    \caption{(a) Linear injection current $\overline{\eta}^{xyz}(0;\omega,-\omega)$ as a function of frequency measured relative to the bulk gap, $\omega-\Delta(\lambda)$, for several values of $\lambda$. (b) Collapse of the rescaled injection-current response $B_2(x,\lambda)$, defined in Eq.~\eqref{eq:B2num}, onto the universal function $\mathcal{B}_2(x)$ [solid line, Eq.~\eqref{eq:B2}] obtained in Ref.~\cite{zhuang_extrinsic_2023} for the intrinsic nonlinear Hall response near a Berry-dipole transition. The horizontal dashed line marks the maximum $\mathcal{B}_2(2)=1/(12\pi^2)$.}    
 \label{fig:Fig6_injection_resolved}
\end{figure*}

The symmetries of our model allow a single independent nonvanishing component for each of the linear and circular injection-current tensors. The linear injection current $\overline{\eta}^{xyz}(0;\omega,-\omega)$, shown in Fig.~\ref{fig:Fig6_injection_resolved}(a), and the circular injection current $\widetilde{\eta}^{xxz}(0;\omega,-\omega)$, shown in Fig.~\ref{fig:Fig6_FigApp6_circ_injection}, exhibit qualitatively similar behavior to the shift currents discussed above. In particular, both responses vanish below the bulk gap, evolve continuously within each insulating phase, and exhibit pronounced band-edge resonances whose signs reverse across the Berry-dipole transitions.

To connect these results to the low-energy physics near the transition, we compare them with the analytical expressions of Ref.~\cite{zhuang_extrinsic_2023} for the nonlinear Hall effect in the weakly doped two-band Hopf model near a Berry-dipole transition. Within the low-energy Hopf Hamiltonian, the $xyz$ component of the intrinsic nonlinear Hall conductivity is shown to be governed by the universal function
\begin{equation}
\mathcal{B}_2(x) = \frac{2(x-1)^{3/2}}{3\pi^2 x^3}\,\Theta(x-1) \,, \qquad x=\frac{\mu}{m^2}\,,
\label{eq:B2}
\end{equation}
where $\mu$ is the chemical potential, $m=\lambda_c-\lambda$ is the effective mass, and $\Theta(x)$ is the Heaviside step function.

For the particle--hole-symmetric spectrum considered here, this motivates the identification $\mu=\omega/2$ and the definition of the rescaled injection-current response
\begin{equation}
B_2(x,\lambda) = \frac{\hbar^2}{e^3}
\frac{4\,\overline{\eta}^{xyz}(0;\omega,-\omega)}
{\pi x\,\Delta\chi_c\,\operatorname{sgn}(m)}\,,
\label{eq:B2num}
\end{equation}
where $x=\omega/(2m^2)$ and $\Delta\chi_c$ is the change in the Hopf invariant across the transition.

\begin{figure*}[t]
    \centering
    \includegraphics[width=\linewidth]{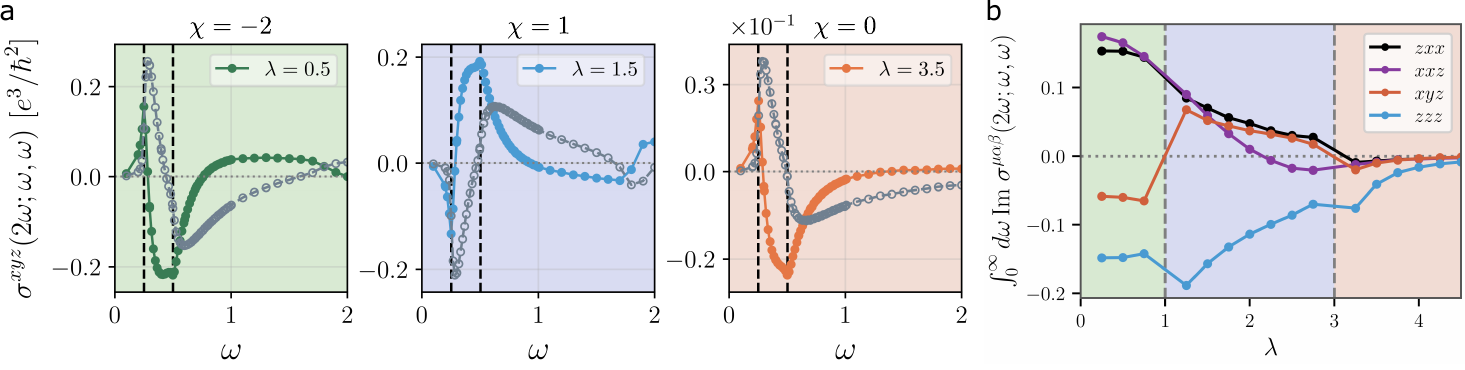}
    \caption{Second-harmonic generation (SHG) conductivity of the Hopf insulator model. (a) Frequency-resolved $xyz$ component for $\lambda=0.5$, $1.5$, and $3.5$. Real and imaginary parts are shown by colored and gray markers, respectively. Vertical dashed lines mark the one- and two-photon resonance energies, $\omega=\Delta(\lambda)$ and $\omega=\Delta(\lambda)/2$, respectively. (b) Frequency-integrated imaginary part of the SHG conductivity for the four components, $xyz$, $zzz$, $zxx$, and $xxz$, as functions of $\lambda$.}
    \label{fig:Fig7_shg}
\end{figure*}

As shown in Fig.~\ref{fig:Fig6_injection_resolved}(b), the rescaled response $B_2(x,\lambda)$ approaches $\mathcal{B}_2(x)$ as $\lambda\to\lambda_c=3$, corresponding to the gap closing at $\Gamma$. In particular, $B_2(x,\lambda)$ reproduces two characteristic features of $\mathcal{B}_2(x)$: the onset of interband transitions once $\omega$ exceeds the gap $2m^2$ ($x=1$), and the maximum at $x=2$, with universal height $\mathcal{B}_2(2)=1/(12\pi^2)$. The agreement improves as $\lambda\to\lambda_c$, as expected since the universal function is exact only for the leading-order continuum Hamiltonian around the gap-closing point. The full lattice Hamiltonian also contains higher-order momentum-dependent terms, which introduce corrections to the dispersion, velocities, and interband matrix elements. At fixed $x>1$, these corrections can be expanded as
\begin{equation}
B_2(x,\lambda)=\mathcal{B}_2(x)+(\lambda-\lambda_c)C_1(x)
+\mathcal{O}\big((\lambda-\lambda_c)^2\big),
\end{equation}
where $C_1(x)$ is a nonuniversal function determined by the details of the lattice Hamiltonian. The leading correction, however, changes sign across the transition ($\lambda=\lambda_c$), accounting for the opposite deviations from the universal curve observed below and above $\lambda_c=3$. At higher frequencies, additional contributions from regions of the BZ away from the gap-closing point become relevant, limiting the applicability of the continuum theory. Very close to $\lambda_c$, the accuracy of the numerical collapse is limited by the finite broadening $\eta_0$ and momentum resolution. The collapse becomes exact in the scaling limit $\lambda\to\lambda_c$ at fixed $x$, provided that the broadening and momentum spacing remain small compared to $m^2$ and $|m|$, respectively.

An analogous scaling collapse is obtained for the linear shift current, as shown in Fig.~\ref{fig:FigApp8_shift_collapse}. The rescaled $zzz$ component also collapses onto $\mathcal{B}_2(x)$, while the $xxz$ and $zxx$ components follow a different universal scaling function with vanishing integral over the rescaled frequency $x$ (Appendix~\ref{App_subsec:shift_collapse}). This distinction explains the discontinuity of the frequency-integrated $zzz$ response across each Berry-dipole transition, in contrast to the continuous behavior of the other two components [Fig.~\ref{fig:Fig5_integrated_shift_injection}(a)].

Finally, the frequency-integrated linear and circular injection currents are shown in Fig.~\ref{fig:Fig5_integrated_shift_injection}(b) and (c), respectively, as functions of $\lambda$. Both responses are continuous across the transitions and, as for the linear shift current, are suppressed as the model approaches the atomic insulator limit. Among all the dc responses considered, the $xyz$ component of the linear injection current, corresponding to a photocurrent along $x$ induced by linearly polarized light with electric-field components along $y$ and $z$, exhibits the clearest correspondence with the Hopf invariant: its frequency-integrated response approximately tracks the sign of $\chi$ in the topologically nontrivial phases,
\begin{equation}
\operatorname{sgn}\left[\int_0^\infty d\omega\,
\overline{\eta}^{xyz}(0;\omega,-\omega)\right]
\approx\operatorname{sgn}(\chi)\,,
\label{eq:apparent_quant}
\end{equation}
reflecting the transformation properties of the band-edge signatures of the Berry-dipole transitions throughout the insulating phases, together with the comparatively small spectral weight of the continuum contributions at higher frequencies.

\subsection{SHG}

The SHG spectra for the $xyz$ tensor component are shown in Fig.~\ref{fig:Fig7_shg}(a); the spectra for all four symmetry-inequivalent nonvanishing components ($xyz$, $zzz$, $xxz$, and $zxx$) over an extended frequency range are given in Appendix~\ref{App:Additional_numerical} (Fig.~\ref{fig:FigApp7_shg}). In contrast to the dc photocurrents, the real and imaginary parts of the SHG conductivity are related by generalized Kramers--Kronig relations~\cite{scandolo_kramers-kronig_1995}. SHG exhibits both one- and two-photon resonances, occurring at $\omega=\Delta(\lambda)$ and $\omega=\Delta(\lambda)/2$, respectively. Below the two-photon resonance, the $xyz$ component is purely real, whereas the $zzz$, $xxz$, and $zxx$ components are purely imaginary. This follows from the antiunitary mirror symmetry $M_x\mathcal{T}$: below the two-photon threshold ($\omega<\Delta(\lambda)/2$), all energy denominators are real, and $M_x\mathcal{T}$ requires $\sigma^{\mu\alpha\beta}(2\omega;\omega,\omega)=-(-1)^{n_x}[\sigma^{\mu\alpha\beta}(2\omega;\omega,\omega)]^*$, with $n_x$ the number of $x$ indices, so that the $xyz$ component is real and the other components are purely imaginary. All components vanish as $\omega\to0$.

We next consider the frequency-integrated SHG response. The sum rule of Ref.~\cite{scandolo_kramers-kronig_1995}, which requires only causality and decay of the SHG conductivity faster than $1/\omega$, also satisfied here [Eq.~\eqref{eq:App:SHG-VG}], implies
\begin{equation}
    \int_0^\infty d\omega\,\operatorname{Re}\sigma_{\rm SHG}^{\mu\alpha\beta}(\omega)=0\,,
    \label{eq:shg-real-integral}
\end{equation}
i.e., the real part of the SHG conductivity has zero net spectral weight, with positive and negative contributions canceling exactly upon frequency integration, as we confirm numerically. The frequency-integrated imaginary part, in contrast, is generally nonzero. Fig.~\ref{fig:Fig7_shg}(b) shows the frequency-integrated imaginary SHG conductivity for the four components, $xyz$, $zzz$, $zxx$, and $xxz$, as functions of $\lambda$. As for the dc photocurrents, all components are strongly suppressed deep in the trivial phase. The $xyz$ component exhibits the clearest correspondence with the sign of the Hopf invariant, similar to that observed for the frequency-integrated linear injection current [Eq.~\eqref{eq:apparent_quant}].

\section{Discussion}
\label{sec:discussion}

The characteristic sign reversal of the band-edge peaks across the Berry-dipole transitions, observed in Sec.~\ref{sec:results}, can be understood from the relation between the leading-order low-energy Bloch Hamiltonians on the two sides of the transition, which can be written as
\begin{equation}
\mathbf d(\mathbf q;-m)=R\,\mathbf d(S\mathbf q;m)\,,
\label{eq:phase_map}
\end{equation}
where $\mathbf q$ is measured from the gap-closing momentum, $m$ is the effective mass, and $R$ and $S$ are orthogonal transformations acting on pseudospin and momentum, respectively. Each response is a BZ integral of resonant factors, set by the interband energies $\omega_{nm}$, multiplied by geometric weights built from interband dipole matrix elements, their generalized derivatives, and velocity differences (Appendix~\ref{App:NLOR_expressions}). Since $|\mathbf d|$ is preserved by Eq.~\eqref{eq:phase_map}, the resonant factors map onto each other under the change of integration variable $\mathbf q\to S\mathbf q$, so that the transformation of each response is determined entirely by that of its geometric weights.

A proper pseudospin transformation $R$ relates the Bloch states by a unitary map and leaves these geometric weights unchanged, whereas an improper transformation is antiunitary and maps them to their complex conjugates. A diagonal momentum transformation $S=\mathrm{diag}(s_x,s_y,s_z)$, on the other hand, multiplies a tensor component $\mu\alpha\beta$ by a factor $p_S=s_\mu s_\alpha s_\beta=s_x^{n_x}s_y^{n_y}s_z^{n_z}$, where $n_i$ counts the occurrences of index $i$. Combining the two transformations [Eq.~\eqref{eq:phase_map}], the linear shift and circular injection currents acquire the factor $(\det R)p_S$, whereas the circular shift and linear injection currents acquire $p_S$ (Appendix~\ref{App:NLOR_expressions}). For SHG, a proper $R$ multiplies the full conductivity by $p_S$. An improper $R$ instead leaves the real parts of the geometric weights unchanged and reverses their imaginary parts, so that the SHG contributions from the real and imaginary parts, $\mathrm{SHG}_{\mathrm R}$ and $\mathrm{SHG}_{\mathrm I}$, acquire $p_S$ and $-p_S$, respectively. The full SHG tensor therefore has no definite parity under such a transformation.
 
\begin{table*}[t]
\caption{Transformation properties of the band-edge contributions to the second-order optical responses across two-band gap closing points related by Eq.~\eqref{eq:phase_map}, where $R$ and $S$ are the pseudospin and momentum transformations relating the two sides of the transition. LS (CS) and LI (CI) denote linear (circular) shift and injection currents, and $\mathrm{SHG}_{\mathrm I}$ ($\mathrm{SHG}_{\mathrm R}$) the SHG contribution from the imaginary (real) parts of the geometric weights. The quadrupole row refers to the $Q_{xy}$ model introduced in Eq.~\eqref{eq:quadrupole}; other quadrupolar components are discussed in Appendix~\ref{app:quadrupole}.}
\label{tab:comparison}
\begin{ruledtabular}
\begin{tabular}{lccc}
Gap closing & $(R,S)$ & \shortstack{LS, CI, $\mathrm{SHG}_{\mathrm I}$} & \shortstack{CS, LI, $\mathrm{SHG}_{\mathrm R}$} \\
\hline
Dirac (warped) & $(R_z,\mathds{1})$ & $-$ & $+$ \\
Dirac (odd $d_z$) & $(\mathcal I_d,\mathcal I_k)$ & $+$ & $-$ \\
Berry dipole & $(C_{2z},M_z)$ & $(-1)^{n_z}$ & $(-1)^{n_z}$ \\
Berry quadrupole ($Q_{xy}$ example) & $(R_y,M_z)$ & $(-1)^{n_z+1}$ & $(-1)^{n_z}$ \\
\end{tabular}
\end{ruledtabular}
\end{table*}

At a conventional two-band Dirac gap closing, the mass enters linearly through $d_z$, and the gap reopens with a band inversion. For a Dirac model with inversion broken by a warping term in $d_{x,y}$, the mass reversal is implemented by the reflection $d_z\to-d_z$ at fixed momentum, so that only the linear shift (LS) and circular injection (CI) currents, together with $\mathrm{SHG}_{\mathrm I}$, change sign. If instead inversion is broken by an odd-in-momentum term in $d_z$, the mass reversal is implemented by $\mathbf d\to-\mathbf d$ combined with $\mathbf q\to-\mathbf q$. Both transformations are improper, giving $\det R=-1$ and $p_S=(-1)^3=-1$, so that the LS, CI, and $\mathrm{SHG}_{\mathrm I}$ responses are unchanged, whereas the CS, LI, and $\mathrm{SHG}_{\mathrm R}$ responses reverse sign (Table~\ref{tab:comparison}). These relations are consistent with shift-current calculations for the Haldane model~\cite{yan_precise_2018,sivianes_shift_2023} and with related studies of optical responses at Dirac gap closing points~\cite{tan_enhancement_2016,dutta_nonlinear_2025,ahn_riemannian_2022}.

At the Berry-dipole transition, by contrast, the gap reopens without a band inversion (Sec.~\ref{sec:model}). The two sides of the transition are related by a momentum reflection $M_z:q_z\to-q_z$ combined with a proper pseudospin rotation $C_{2z}$ about $d_z$. As a result, all second-order responses, including both $\mathrm{SHG}_{\mathrm I}$ and $\mathrm{SHG}_{\mathrm R}$, acquire the same factor $(-1)^{n_z}$. Since all the nonvanishing tensor components of the responses considered in Sec.~\ref{sec:results} contain an odd number of $z$ indices, their leading band-edge contributions reverse sign across the Berry-dipole transition. This sign reversal holds for all rotation-symmetric Berry dipoles of Ref.~\cite{nelson_delicate_2022}, independently of their dipole spin and helicity, and is consistent with the sign reversal of the nonlinear Hall response of the weakly doped MRW model~\cite{zhuang_extrinsic_2023} and of the linear shift current in a two-dimensional mirror-symmetric analogue of the Berry dipole~\cite{alexandradinata_quantization_2024}.

To illustrate that the simultaneous sign reversal of all response components is a consequence of the transformation properties of Berry-dipole transitions, rather than a generic signature of a transition that changes the Hopf invariant, we construct continuum and lattice models of a Hopf transition mediated by a quadrupolar singularity of the Berry curvature (Appendix~\ref{app:quadrupole}), in which the Hopf invariant changes by two while the rotation-protected RTP invariants remain trivial. Here, unlike at the Berry-dipole transition, the two groups of second-order responses acquire opposite mass-reversal factors (Table~\ref{tab:comparison}): LS, CI, and $\mathrm{SHG}_{\mathrm I}$ are even in $m$, whereas CS, LI, and $\mathrm{SHG}_{\mathrm R}$ are odd, as illustrated by the explicit LS and LI spectra in Eq.~\eqref{eq:quadrupole-spectra}. The origin of this difference lies in the Berry-curvature distribution at the gap closing. For a mass-reversal relation of the form of Eq.~\eqref{eq:phase_map}, the radial component of the Berry curvature at $m=0$, $F(\mathbf q)=\mathbf q\cdot\boldsymbol{\Omega}_{\mathbf{q}}$, satisfies
\begin{equation}
F(\mathbf q)=(\det R)(\det S)F(S\mathbf q).
\end{equation}
Thus, when $S$ is a momentum reflection ($\det S=-1$), a mirror-odd (mirror-even) radial distribution corresponds to a proper (improper) pseudospin transformation. This illustrates how the multipolar structure of the Berry curvature at the gap closing controls the behavior of the optical response across the topological transition. We classify the quadrupolar components by the irreps of the cubic group $O_h$ (as for $d$ orbitals). The transformation properties of those that can be realized with spinors of the form $\eta_{\mathbf q}=(f_1+if_2,\,f_3+im)^T$ are summarized in Table~\ref{tab:quadrupole-models} of Appendix~\ref{app:quadrupole}.

In summary, Table~\ref{tab:comparison} illustrates how the transformation properties of the low-energy Hamiltonian, reflected in the multipolar structure of the Berry curvature at the gap closing, govern the sign reversals of nonlinear optical responses across topological transitions. Our analysis also provides, to our knowledge, the first explicit construction of a Hopf transition mediated by a Berry-quadrupole singularity, at which the Hopf invariant changes by two while the RTP invariants remain trivial. Importantly, these transformation properties constrain only the leading band-edge contributions to the optical spectra. Whether a frequency-integrated response tracks the sign of $\chi$ also depends on the spectral weight of these contributions relative to the continuum throughout the insulating phases Sec.~\ref{sec:results}.

\subsection{Outlook}
\label{sec:outlook}

Engineered systems, such as nitrogen-vacancy (NV) centers~\cite{boyers_exploring_2020,yu_experimental_2020}, in which control parameters take the role of crystal momentum, and electric-circuit lattices, in which a Hopf insulator has already been realized~\cite{wang_realization_2023}, offer natural platforms for testing the signatures of topology of two-band Hopf insulators discussed here, since they realize well-isolated two-band systems, whereas real materials always contain remote bands that necessarily trivialize the delicate Hopf topology of the model. Extending parameter-modulation protocols, already established for measuring quantum geometry~\cite{yu_experimental_2020}, to the parameter-space analogs of the second-order responses studied here could enable observation of the sign reversals expected across Berry-dipole transitions.

Beyond momentum-space Hopf insulators, signatures of Hopf topology could also appear in the nonlinear optical responses of electrons coupled to magnetic hopfions, three-dimensional spin textures recently observed experimentally and characterized by the real-space counterpart of the Hopf invariant~\cite{liu_binding_2018, yu_realization_2023,kent_2021_creation,zheng_hopfion_2023,li_2026_electrically}. In the adiabatic limit, such electrons experience an emergent magnetic field, whose helicity is set by the Hopf invariant of the texture. This raises the question of whether, in hopfion crystals, the real-space Hopf invariant constrains the quantum geometry of the resulting electronic minibands and, when these are gapped, gives rise to characteristic signatures in their nonlinear optical responses. This would extend recent studies of nonlinear transport in hopfion systems~\cite{liu_emergent_2022} to optical frequencies.

\section{Summary}
\label{sec:conclusions}

In this work, we have systematically investigated the second-order optical responses of the two-band MRW Hopf insulator. We have shown how the transformation properties of the Berry-dipole transitions in the model manifest in band-edge resonances of different photocurrent and SHG components, with signatures that persist deep into the insulating phases. As a result, certain components of the frequency-integrated second-order response approximately track the sign of the Hopf invariant. We have gained further insight into this behavior by establishing a connection between the nonlinear optical response in the insulating regime and nonlinear transport in the weakly doped metallic regime of the same model: near the transitions, the rescaled linear injection and shift-current spectra collapse onto universal scaling functions derived from the one governing the nonlinear Hall response. We have also derived an exact identity expressing the circular shift current as the frequency derivative of the linear injection current, valid in any gapped complete two-band model.

More generally, we have shown how the multipole structure of the gap-closing Berry curvature determines which optical responses reverse sign across a topological transition. In this context, we have constructed what is, to our knowledge, the first example of a Hopf transition mediated by a Berry-quadrupole singularity, at which the Hopf invariant changes by two while the RTP invariants remain trivial.

Our results establish nonlinear optical spectra as a probe of topological transitions in Hopf insulators and, for certain response components and in a strongly model-dependent manner, as an approximate probe of the sign of the Hopf invariant itself.

\section*{Acknowledgments}

This work was supported by the Office of Basic Energy Sciences, Division of Materials Sciences and Engineering, U.S. Department of Energy, under Award No. DE-SC0020221.

\onecolumngrid
\appendix
\setcounter{figure}{0}
\renewcommand{\thefigure}{A\arabic{figure}}
\renewcommand{\theHfigure}{appendix.\arabic{figure}}

\section{Second-order optical response tensors of two-band insulators}
\label{App:NLOR_expressions}

Here we collect the expressions used to compute the shift and injection currents and second-harmonic generation (SHG) in both the length gauge (LG) and the velocity gauge (VG). They follow from the general LG~\cite{aversa_nonlinear_1995,sipe_second-order_2000,ibanez-azpiroz_ab_2018} and VG~\cite{ventura_gauge_2017,taghizadeh_linear_2017,parker_diagrammatic_2019} formulations, which simplify for two-band systems. The resulting expressions apply to any tight-binding model of the form of Eq.~\eqref{eq:3d_ins} with both orbitals located at the same site within the diagonal TBA. In the LG, the interband dipole matrix elements are then given entirely by the interband Berry connection of the cell-periodic Bloch states, while in the VG, all light--matter vertices follow from the Peierls substitution as exact $\mathbf{k}$ derivatives of $h(\mathbf{k})$. The following response expressions are given in units of the appropriate combination of $e$ and $\hbar$, where $e$ denotes the signed electron charge, as indicated on the plot axes. Energies and lengths are measured in units of the hopping amplitude and lattice constant, respectively. Details of the numerical implementation are given in Appendix~\ref{App_subsec:numerical_methods}.

The symmetric and antisymmetric parts of the second-order response tensors [Eq.~\eqref{eq:shift-inj-LG}] with respect to the last two indices are defined as
\begin{equation}
\begin{Bmatrix}
\overline{\sigma}^{\mu\alpha\beta}\\
\widetilde{\sigma}^{\mu\alpha\beta}
\end{Bmatrix}
(\omega;\omega_1,\omega_2)
=
\frac{1}{2}
\left[
\sigma^{\mu\alpha\beta}(\omega;\omega_1,\omega_2)
\pm
\sigma^{\mu\beta\alpha}(\omega;\omega_1,\omega_2)
\right],
\end{equation}
and analogously for $\overline{\eta}$ and $\widetilde{\eta}$.

\subsection{Length gauge}
\label{App:NLOR_expressions:LG}

We follow the length-gauge formulations of Refs.~\cite{aversa_nonlinear_1995,sipe_second-order_2000}, retaining all contributions allowed in the absence of time-reversal symmetry ($\mathcal{T}$).

\textit{Shift current.} The linear and circular shift-current responses are given by
\begin{equation}
\begin{Bmatrix}\overline{\sigma}^{\mu\alpha\beta}\\ \widetilde{\sigma}^{\mu\alpha\beta}\end{Bmatrix}(0;\omega,-\omega)=-\frac{i\pi}{4}\!\int[d\mathbf{k}]\sum_{n,m=1,2}f_{nm} \big(r^\alpha_{mn}r^\beta_{nm;\mu} \pm r^\beta_{mn}r^\alpha_{nm;\mu}\big) \left[\delta(\omega_{mn}-\omega)\pm\delta(\omega_{nm}-\omega)\right],
\label{eq:App:shift}
\end{equation}
where $\int[d\mathbf k]=\int_{\rm BZ}d^3k/(2\pi)^3$, $\varepsilon_n$ and $f_n$ denote the band energies and occupations, respectively, $\omega_{nm}=\varepsilon_n-\varepsilon_m$, and $f_{nm}=f_n-f_m$. The velocity matrix elements are $v^\mu_{nm}=h^\mu_{nm}$, where $h^{\mu\alpha\cdots}_{nm}=\langle u_n|\partial_{k_\mu}\partial_{k_\alpha}\cdots h|u_m\rangle$, and $\Delta^\mu_{nm}=v^\mu_{nn}-v^\mu_{mm}$ is the velocity difference. The interband dipole matrix elements and their generalized derivative are given as
\begin{equation}
r^\mu_{nm}=\frac{v^\mu_{nm}}{i\omega_{nm}},
\qquad
r^\mu_{nm;\alpha}=-\frac{i\,h^{\mu\alpha}_{nm}}{\omega_{nm}}
+\frac{i\left(v^\mu_{nm}\Delta^\alpha_{nm}+v^\alpha_{nm}\Delta^\mu_{nm}\right)}{\omega_{nm}^2}
\qquad (n\neq m),
\label{eq:App:genderiv}
\end{equation}
both derived in Appendix~\ref{App:two-bands_no-truncation}, which shows that they involve no approximation in complete two-band models, so that the computed responses are exact properties of the model rather than artifacts of a truncated basis. The term involving $h^{\mu\alpha}_{nm}$ vanishes whenever $\partial_{k_\mu}\partial_{k_\alpha}h$ has no interband matrix elements, as for linear $\mathbf{k}\cdot\mathbf{p}$ models or, as in Ref.~\cite{sipe_second-order_2000}, for Hamiltonians quadratic in $\mathbf k$ with a band-independent coefficient, but it is generally nonzero in tight-binding models. Since $r_{mn}=r_{nm}^*$ and $r_{mn;\mu}=r_{nm;\mu}^*$, $\overline{\sigma}$ is real and $\widetilde{\sigma}$ is purely imaginary; $\widetilde{\sigma}$ vanishes in $\mathcal{T}$-symmetric systems.

\textit{Injection current.} The linear and circular injection-current responses, which take the same form for any number of non-degenerate bands, are given by
\begin{equation}
\begin{Bmatrix}\overline{\eta}^{\mu\alpha\beta}\\ \widetilde{\eta}^{\mu\alpha\beta}\end{Bmatrix}(0;\omega,-\omega)=\frac{\pi}{2}\!\int[d\mathbf{k}]\sum_{n,m=1,2}f_{nm}\,\Delta^\mu_{mn}\big(r^\beta_{nm}r^\alpha_{mn}\pm r^\alpha_{nm}r^\beta_{mn}\big)\,\delta(\omega_{mn}-\omega) \,. 
\label{eq:App:inj}
\end{equation}
Here $\overline{\eta}$ is real and $\widetilde{\eta}$ is purely imaginary. The linear part vanishes under $\mathcal{T}$.

\textit{SHG.} For two bands, the SHG response is given by
\begin{equation}
\begin{gathered}
\sigma^{\mu\alpha\beta}(2\omega;\omega,\omega)=\frac{1}{2}\!\int[d\mathbf{k}]\sum_{n,m=1,2}f_{mn}\left[I^{\mu\alpha\beta}_{nm}(\omega)+I^{\mu\beta\alpha}_{nm}(\omega)\right],
\\
I^{\mu\alpha\beta}_{nm}(\omega)=\frac{2\omega\,r^\mu_{mn}}{\omega_{nm}-2\omega}\left[\frac{r^\alpha_{nm;\beta}}{\omega_{nm}-\omega}-\frac{r^\alpha_{nm}\Delta^\beta_{nm}}{(\omega_{nm}-\omega)^2}\right]
-\frac{\omega\,r^\alpha_{nm}}{\omega_{nm}-\omega}\left[\frac{r^\beta_{mn;\mu}}{\omega_{nm}+\omega}-\frac{r^\beta_{mn}\Delta^\mu_{nm}}{(\omega_{nm}+\omega)^2}\right],
\end{gathered}
\label{eq:App:SHG-LG}
\end{equation}
which follows from Eqs.~(30) and (32) of Ref.~\cite{aversa_nonlinear_1995} with $\sigma=-2i\omega\chi$. The continuation $\omega\to\omega+i\eta_0$ applies to every occurrence of $\omega$, i.e., $2\omega\to2(\omega+i\eta_0)$. Both terms of $I^{\mu\alpha\beta}_{nm}(\omega)$ involve intraband motion~\cite{sipe_second-order_2000}: the first is the interband polarization modified by the intraband motion of the photoexcited coherence, with both one- and two-photon resonances, and the second is the intraband current, with only one-photon resonances.

\subsection{Velocity gauge}
\label{App:NLOR_expressions:VG}

In the VG~\cite{parker_diagrammatic_2019}, the second-order response tensor, with $\omega=\omega_1+\omega_2$, is given by
\begin{equation}
\sigma_{\text{VG}}^{\mu\alpha\beta}(\omega;\omega_1,\omega_2)=-\frac{1}{2\omega_1\omega_2}\!\int[d\mathbf{k}]\left[K^{\mu\alpha\beta}(\omega_1,\omega_2)+K^{\mu\beta\alpha}(\omega_2,\omega_1)\right],
\label{eq:App:sigmaVG}
\end{equation}
where $K=K_1+K_2+K_3+K_4$ with
\begin{equation}
\begin{gathered}
K_1^{\mu\alpha\beta}=\frac{1}{2}\sum_{n=1,2} f_n h^{\mu\alpha\beta}_{nn},\qquad
K_2^{\mu\alpha\beta}=-\sum_{n,m=1,2}\frac{f_{nm}\,h^\beta_{nm}h^{\mu\alpha}_{mn}}{\omega_2-\omega_{nm}},\qquad
K_3^{\mu\alpha\beta}=-\frac{1}{2}\sum_{n,m=1,2}\frac{f_{nm}\,h^{\alpha\beta}_{nm}h^{\mu}_{mn}}{\omega-\omega_{nm}},\\
K_4^{\mu\alpha\beta}=\sum_{n,m,p=1,2}\frac{h^\mu_{pn}}{\omega-\omega_{np}}\left[\frac{f_{nm}\,h^\beta_{nm}h^\alpha_{mp}}{\omega_2-\omega_{nm}}-\frac{f_{mp}\,h^\alpha_{nm}h^\beta_{mp}}{\omega_2-\omega_{mp}}\right].
\end{gathered}
\label{eq:App:K}
\end{equation}
Here $K_1$ is the nonresonant Fermi-sea term. $K_2$ describes the coupling through the single-photon vertex $h^\beta$ and the field-dressed current vertex $h^{\mu\alpha}$, and contains only the one-photon resonance at $\omega_{nm}=\omega_2$. $K_3$ describes the simultaneous coupling to two photons through the vertex $h^{\alpha\beta}$ and contains only the resonance at the sum frequency $\omega_{nm}=\omega$. $K_4$ describes the sequential coupling to two photons and contains both types of resonances. All band indices run over the two bands, as indicated. The factor $1/2$ in Eq.~\eqref{eq:App:sigmaVG} accounts for symmetrization over the two incident frequency--polarization pairs.

\textit{Shift and injection currents.} For the dc response, we take the complex incident frequencies $z_\pm=\pm\omega_1+i\eta_0$, so that the complex output frequency is $2i\eta_0$. At finite $\eta_0$, $\sigma_{\text{VG}}^{\mu\alpha\beta}(0;\omega_1,-\omega_1)$ then contains both the injection current, which diverges as $1/\eta_0$ and arises from the terms of $K_4$ with $p=n$, and the shift current,
\begin{equation}
\sigma_{\text{VG}}^{\mu\alpha\beta}(0;\omega_1,-\omega_1)=\frac{\eta^{\mu\alpha\beta}(0;\omega_1,-\omega_1)}{2\eta_0}+\mathcal{O}(\eta_0^0).
\end{equation}
Since our model breaks $\mathcal{T}$, this applies to both the linear and the circular components. The injection currents in the LG [Eq.~\eqref{eq:App:inj}] (left-hand side) are related to the VG response (right-hand side) by
\begin{equation}
\begin{Bmatrix}\overline{\eta}^{\mu\alpha\beta}\\ \widetilde{\eta}^{\mu\alpha\beta}\end{Bmatrix}(0;\omega_1,-\omega_1)=\lim_{\eta_0\to0}2\eta_0\begin{Bmatrix}\overline{\sigma}_{\text{VG}}^{\mu\alpha\beta}\\ \widetilde{\sigma}_{\text{VG}}^{\mu\alpha\beta}\end{Bmatrix}(0;\omega_1,-\omega_1),
\label{eq:App:inj-VG}
\end{equation}
as we also show numerically in Appendix~\ref{App:Gauge_equivalence} (Fig.~\ref{fig:FigApp3_VG_LG_injection}). The shift currents in the LG [Eq.~\eqref{eq:App:shift}] correspond to the broadening-independent part of the VG response (Figs.~\ref{fig:FigApp1_VG_eta0_dependence} and~\ref{fig:FigApp2_VG_LG_comparison}).

\textit{SHG.} For $\omega_1=\omega_2=\omega$, Eq.~\eqref{eq:App:sigmaVG} gives
\begin{equation}
\sigma^{\mu\alpha\beta}(2\omega;\omega,\omega)=-\frac{1}{2\omega^2}\!\int[d\mathbf{k}]\left[K^{\mu\alpha\beta}(\omega,\omega)+K^{\mu\beta\alpha}(\omega,\omega)\right],
\label{eq:App:SHG-VG}
\end{equation}
where the continuation $\omega\to\omega+i\eta_0$ is applied consistently to all frequency-dependent factors, including the prefactor and the two-photon denominators. With this prescription, the LG and VG expressions are equivalent after BZ integration for all tensor components in the complete two-band model.

\textit{Vanishing of $K_1$.} For our two-band Hamiltonian [Eq.~\eqref{eq:3d_ins}] at half filling, $K_1^{\mu\alpha\beta}=-\tfrac12\,\hat{d}\cdot\partial_\mu\partial_\alpha\partial_\beta\mathbf d$. Note that the normalized vector $\hat{d}$ comes from the occupied-band expectation value $\langle u^-|\boldsymbol\sigma|u^-\rangle=-\hat{d}$, whereas the derivatives act on the Hamiltonian $h=\mathbf d\cdot\boldsymbol\sigma$ and thus on the unnormalized vector $\mathbf d$. For the Hopf insulator model of Eq.~\eqref{eq:hopf_map}, its BZ integral vanishes: the twofold rotation and antiunitary mirror symmetries force the integrated third-derivative term to vanish unless all three derivative indices differ, while $\partial_x\partial_y\partial_z\mathbf d=0$ identically for this model.

\subsection{Generalized derivative in two-band tight-binding models versus truncated bases}
\label{App:two-bands_no-truncation}

The interband dipole matrix elements entering the length-gauge expressions for the shift and injection currents and SHG [Eqs.~\eqref{eq:App:shift}--\eqref{eq:App:SHG-LG}] are given by the off-diagonal
Berry connection
\begin{equation}
r^{\mu}_{nm} \equiv (1-\delta_{nm})\, A^{\mu}_{nm} = \frac{h^{\mu}_{nm}}{i\omega_{nm}} \qquad (n\neq m) \,,
\label{eq:interb_pos_op_velocity}
\end{equation}
with $A^{\mu}_{nm} = i\langle u_n|\partial_\mu u_m \rangle$. Differentiating the eigenvalue equation $h(\mathbf{k})|u_{m}\rangle=\varepsilon_{m}|u_{m}\rangle$ with respect to $k_\mu$ and projecting onto $\langle u_n|$ gives \begin{equation}
\langle u_n|\partial_\mu h|u_m\rangle + \varepsilon_n\langle u_n|\partial_\mu u_m\rangle
= \partial_\mu\varepsilon_m\,\delta_{nm} + \varepsilon_m\langle u_n|\partial_\mu u_m\rangle .
\end{equation}
For $n\neq m$, this yields $\langle u_n|\partial_\mu u_m\rangle=-h^\mu_{nm}/\omega_{nm}$, and hence Eq.~\eqref{eq:interb_pos_op_velocity}. For $n=m$, it yields $\partial_\mu\varepsilon_n=h^\mu_{nn}$, so that $\Delta^\mu_{nm}=\partial_\mu\omega_{nm}$. Here $h^\mu_{nm}=\langle u_n|\partial_\mu h|u_m\rangle$ is the velocity matrix element.

The generalized derivative of the dipole matrix element is defined as~\cite{aversa_nonlinear_1995,sipe_second-order_2000}
\begin{equation}
r^{\mu}_{nm;\alpha} \equiv \partial_{\alpha} r^{\mu}_{nm} - i\left(A^{\alpha}_{nn}-A^{\alpha}_{mm}\right) r^{\mu}_{nm} \,.
\label{eq:generalized_deriv}
\end{equation}
Differentiating $h^\mu_{nm}$ with respect to $k_\alpha$ and using the two-band completeness relation $\sum_{l}|u_l\rangle\langle u_l|=\mathbb{I}$, with $\langle\partial_\alpha u_n|u_l\rangle=iA^\alpha_{nl}$ and $\langle u_l|\partial_\alpha u_m\rangle=-iA^\alpha_{lm}$, gives for $n\neq m$\begin{equation}
\begin{gathered}
\partial_\alpha h^\mu_{nm}
 = h_{nm}^{\mu\alpha} + \langle \partial_\alpha u_n | \partial_\mu h | u_m \rangle  + \langle u_n | \partial_\mu h | \partial_\alpha u_m \rangle  = h_{nm}^{\mu\alpha} + i\sum_{l \in \{n,m\}}\left( A^\alpha_{nl}\, h^\mu_{lm} - h^\mu_{nl}\, A^\alpha_{lm}\right)  = \\
 = h_{nm}^{\mu\alpha} + i\left(A^\alpha_{nn}-A^\alpha_{mm}\right) h^\mu_{nm}
 - i A^\alpha_{nm}\,\Delta^\mu_{nm} \,.
\label{eq:App:deriv_velocity}
\end{gathered}
\end{equation}
Inserting Eq.~\eqref{eq:App:deriv_velocity} and $\partial_\alpha\omega_{nm}=\Delta^\alpha_{nm}$ into $\partial_\alpha r^\mu_{nm}=\partial_\alpha\!\left(-ih^\mu_{nm}/\omega_{nm}\right)$, the intraband Berry connections cancel against the second term of Eq.~\eqref{eq:generalized_deriv}. With $A^\alpha_{nm}=-ih^\alpha_{nm}/\omega_{nm}$, this gives Eq.~\eqref{eq:App:genderiv}. The result is exact because the completeness relation is used without truncation, and it coincides with the general expression~\cite{sipe_second-order_2000,ibanez-azpiroz_ab_2018} without the sum over intermediate bands.

This differs from two-band descriptions obtained by truncating a Schr\"odinger-type Hamiltonian $H_0=\mathbf{p}^2/2m+V(\mathbf{r})$ with a local potential $V$, for which $\partial_\mu\partial_\alpha H_0(\mathbf k)=(\hbar^2/m)\,\delta_{\mu\alpha}$ and all interband matrix elements $h^{\mu\alpha}_{nm}$ vanish. The generalized derivative obtained from the sum rule for the generalized derivative, i.e., its expression as a sum over intermediate bands following from $[\hat r^\alpha,\hat p^\beta]=i\hbar\,\delta_{\alpha\beta}$~\cite{aversa_nonlinear_1995,sipe_second-order_2000}, then retains only the second term of Eq.~\eqref{eq:App:genderiv}, and the commutator identities relating the two gauges are violated, leading to gauge discrepancies and spurious low-frequency divergences in the velocity gauge (VG)~\cite{aversa_nonlinear_1995,taghizadeh_linear_2017}. In our tight-binding model, by contrast, $h(\mathbf{k})$ consists of trigonometric functions of $\mathbf{k}$ arising from the hopping terms, so its second derivatives do not vanish and the interband matrix elements $h^{\mu\alpha}_{nm}$ are generally nonzero. Likewise, the Peierls substitution generates the vertices $h^{\mu\alpha}$ and $h^{\mu\alpha\beta}$ entering $K_1$--$K_3$ in Eq.~\eqref{eq:App:K} to all orders, so that the apparent $1/(\omega_1\omega_2)$ divergences of Eq.~\eqref{eq:App:sigmaVG} cancel and the VG and LG expressions coincide for vanishing broadening~\cite{ventura_gauge_2017,parker_diagrammatic_2019}. In an effective two-band model of a larger system, the terms $h^{\mu\alpha}_{nm}$ partly reflect the $\mathbf k$-dependence generated by remote bands, although they are not equivalent to virtual transitions through those bands~\cite{alexandradinata_quantization_2024}. The two-band responses computed here are therefore exact properties of the model rather than artifacts of a truncated basis.

\section{Hopf invariant via the interband transition dipole}
\label{App_subsec:Hopf_derivation}

\subsection{Hopf invariant as the helicity of the interband transition dipole}
\label{App_subsec:Hopf_helicity}

Here we derive Eq.~\eqref{eq:chi_dipole_main} of the main text. For the two-band Hopf model [Eqs.~\eqref{eq:map} and~\eqref{eq:hopf_map}], we choose the eigenstates to satisfy $|u^-_{\mathbf k}\rangle=i\sigma_y|u^+_{\mathbf k}\rangle^*$, which ensures that the corresponding intraband Berry connections are related by $\mathbf A^{--}_{\mathbf k}=-\mathbf A^{++}_{\mathbf k}$. With this choice, the eigenstates are given in terms of $\eta_{\mathbf k}$ as
\begin{equation}
  |u^+_{\mathbf k}\rangle=\frac{\eta_{\mathbf k}}{|\eta_{\mathbf k}|},
  \qquad
  |u^-_{\mathbf k}\rangle   =\frac{1}{|\eta_{\mathbf k}|}\begin{pmatrix}\eta_2^*\\-\eta_1^*\end{pmatrix} \,,
  \label{eq:eigenstates}
\end{equation}
with energies $\varepsilon^\pm_{\mathbf k}=\pm|\eta_{\mathbf k}|^2$. In the insulating phases, where $\eta_{\mathbf k}\neq0$, these eigenstates are smooth and periodic over the BZ.

The position operator in the Bloch basis is given as~\cite{sipe_second-order_2000,ahn_riemannian_2022},
\begin{equation}
  \mathbf r^{nm}_{\mathbf k}=\delta_{nm}\,i\nabla_{\mathbf k}+\mathbf A^{nm}_{\mathbf k},
  \qquad
  \mathbf A^{nm}_{\mathbf k}=i\langle u^n_{\mathbf k}|\nabla_{\mathbf k}u^m_{\mathbf k}\rangle, \qquad n,m\in\{-,+\},
  \label{eq:position}
\end{equation}
where the second term contains the intraband ($n=m$) and interband ($n\neq m$) Berry connections, while the first term acts as a derivative on the $\mathbf k$-dependence of the intraband components. The intraband connections are real, since differentiating $\langle u^n_{\mathbf k}|u^n_{\mathbf k}\rangle=1$ gives $\mathrm{Re}\langle u^n_{\mathbf k}|\nabla_{\mathbf k}u^n_{\mathbf k}\rangle=0$.
For $n\neq m$, the $\delta_{nm}$ term  in Eq.~\eqref{eq:position} vanishes, so one obtains that the interband transition dipole is given via the interband Berry connection alone, 
\begin{equation}
\mathbf{r}_{\mathbf{k}}\equiv\mathbf r^{+-}_{\mathbf k} = \mathbf A^{+-}_{\mathbf k} \,.
\end{equation}
We additionally  introduce the difference of intraband connections
$\boldsymbol{l}_{\mathbf{k}}$ as
\begin{equation}
  \boldsymbol l_{\mathbf k}=\mathbf A^{++}_{\mathbf k}-\mathbf A^{--}_{\mathbf k} \,.
  \label{eq:def_rl}
\end{equation}

Using the two-band completeness relation that holds exactly in our model, $|u^-_{\mathbf k}\rangle\langle u^-_{\mathbf k}|+|u^+_{\mathbf k}\rangle\langle u^+_{\mathbf k}|=\mathbb I$, the curl of the interband transition dipole is given by
\begin{equation}
  \nabla_{\mathbf k}\times\mathbf r_{\mathbf k}=\nabla_{\mathbf k}\times i \langle u_{\mathbf{k}}^+| \nabla_{\mathbf{k}} u_{\mathbf{k}}^- \rangle
=  i\,\boldsymbol l_{\mathbf k}\times\mathbf r_{\mathbf k}\,,
  \label{eq:curl_dipole}
\end{equation}
where the term involving second derivatives, $\varepsilon_{abc}\,\partial_b\partial_c|u^-_{\mathbf k}\rangle$, vanishes since partial derivatives commute. Equivalently, Eq.~\eqref{eq:curl_dipole} can be rewritten as
\begin{equation}
(\nabla_{\mathbf k}-i\boldsymbol l_{\mathbf k})\times\mathbf r_{\mathbf k}=0 \,.
  \label{eq:curl_dipole2}
\end{equation}
Similarly, we obtain that the Berry curvature is given via the interband transition dipole as
\begin{equation}
\boldsymbol\Omega_{\mathbf k}=\nabla_{\mathbf k}\times\mathbf A^{--}_{\mathbf k}=i\big[\mathbf A^{--}_{\mathbf k}\times\mathbf A^{--}_{\mathbf k} +\mathbf r^{*}_{\mathbf k}\times\mathbf r_{\mathbf k}\big]=i\,\mathbf r^{*}_{\mathbf k}\times\mathbf r_{\mathbf k} \,,
  \label{eq:curv_dipole}
\end{equation}
where the first term vanishes identically. Combining Eqs.~\eqref{eq:curl_dipole} and~\eqref{eq:curv_dipole},
one obtains 
\begin{equation}
  \mathbf r^{*}_{\mathbf k}\cdot(\nabla_{\mathbf k}\times\mathbf r_{\mathbf k}) 
  =-\boldsymbol{l}_{\mathbf{k}} \cdot\boldsymbol\Omega_{\mathbf k} \,,
  \label{eq:pointwise}
\end{equation}
the left-hand side of which is the helicity density of the interband transition dipole. Here Eqs.~\eqref{eq:curl_dipole}--\eqref{eq:pointwise} hold at every $\mathbf k$ in any gauge, with both sides of Eq.~\eqref{eq:pointwise} changing by the same amount under a gauge transformation. The helicity density $\mathbf r^{*}_{\mathbf k}\cdot(\nabla_{\mathbf k}\times\mathbf r_{\mathbf k})$, however, is not gauge invariant.

To relate Eq.~\eqref{eq:pointwise} to the Chern--Simons density, we write $\boldsymbol l_{\mathbf k}=\mathbf s_{\mathbf k}-2\mathbf A_{\mathbf k}$, with $\mathbf s_{\mathbf k}=\mathbf A^{++}_{\mathbf k}+\mathbf A^{--}_{\mathbf k}$, which gives
\begin{equation}
  \mathbf r^{*}_{\mathbf k}\cdot(\nabla_{\mathbf k}\times\mathbf r_{\mathbf k}) =2\,\mathbf A_{\mathbf k}\cdot(\nabla_{\mathbf k}\times\mathbf A_{\mathbf k}) -\mathbf s_{\mathbf k}\cdot\boldsymbol\Omega_{\mathbf k} \,.
  \label{eq:helicity_CS}
\end{equation}
Since $\nabla_{\mathbf k}\times\mathbf A^{++}_{\mathbf k} =i\,\mathbf r_{\mathbf k}\times\mathbf r^*_{\mathbf k}=-\boldsymbol\Omega_{\mathbf k}$ [cf.\ Eq.~\eqref{eq:curv_dipole}], the Berry curvatures of the two bands are opposite, and $\nabla_{\mathbf k}\times\mathbf s_{\mathbf k}=0$, so that $\mathbf s_{\mathbf k}=\nabla_{\mathbf k}\gamma_{\mathbf k}+\mathbf n$ with $\gamma_{\mathbf k}$ periodic and $\mathbf n$ constant. The last term in Eq.~\eqref{eq:helicity_CS} therefore integrates to zero, as $\nabla_{\mathbf k}\gamma_{\mathbf k}\cdot\boldsymbol\Omega_{\mathbf k} =\nabla_{\mathbf k}\cdot(\gamma_{\mathbf k}\boldsymbol\Omega_{\mathbf k})$ is a total divergence and $\mathbf n\cdot\int_{\mathrm{BZ}}d^3k\,\boldsymbol\Omega_{\mathbf k}$ is proportional to the vanishing Chern numbers. Eq.~\eqref{eq:chi_CS} thus becomes
\begin{equation}
  \chi=-\frac{1}{8\pi^2}\int_{\mathrm{BZ}}d^3k\; \mathbf r^{*}_{\mathbf k}\cdot(\nabla_{\mathbf k}\times\mathbf r_{\mathbf k}) \,,
  \label{eq:chi_dipole}
\end{equation}
which is Eq.~\eqref{eq:chi_dipole_main}. Under a gauge transformation $|u^\pm_{\mathbf k}\rangle\to e^{i\theta^\pm_{\mathbf k}}|u^\pm_{\mathbf k}\rangle$, the helicity density changes by $-\nabla_{\mathbf k}\alpha_{\mathbf k}\cdot\boldsymbol\Omega_{\mathbf k}$, with $\alpha_{\mathbf k}=\theta^-_{\mathbf k}-\theta^+_{\mathbf k}$, whereas the integral in Eq.~\eqref{eq:chi_dipole} is the same in any smooth gauge. In the gauge of Eq.~\eqref{eq:eigenstates}, $\mathbf s_{\mathbf k}=0$, and the helicity density equals twice the Chern--Simons density at every $\mathbf k$. 

\subsection{Vanishing of interband torsion and implications for the circular shift current}
\label{App_subsec:Hopf_torsion}

Here we derive the relation between the interband torsion and the circular shift current discussed in Sec.~\ref{sec:hopf-dipole}.
The interband torsion is defined as~\cite{ahn_riemannian_2022}
$T_{mn}^{\mu\alpha\beta}=C_{mn}^{\mu\alpha\beta}-C_{mn}^{\mu\beta\alpha}$,
where $C_{mn}^{\mu\alpha\beta}=r^\mu_{nm}r^\beta_{mn;\alpha}$ is the Hermitian connection. For the band pair $(m,n)=(+,-)$, it reads
\begin{equation}
  T^{+-}_{\mu\alpha\beta}(\mathbf k)
  =r^{\mu*}_{\mathbf k}\big(r^\beta_{\mathbf k;\alpha}-r^\alpha_{\mathbf k;\beta}\big)
  =r^{\mu*}_{\mathbf k}\,\varepsilon_{\alpha\beta\gamma}
  \big[(\nabla_{\mathbf k}-i\boldsymbol l_{\mathbf k})\times\mathbf r_{\mathbf k}\big]_\gamma=0 \,,
  \label{eq:torsion_r}
\end{equation}
where $r^\beta_{\mathbf k;\alpha}=(\partial_\alpha-i\,l_\alpha)\,r^\beta_{\mathbf k}$ is the generalized derivative [Eq.~\eqref{eq:generalized_deriv}], and the last equality follows from Eq.~\eqref{eq:curl_dipole2}. The cyclic sum of the torsion components can be written as
\begin{equation}
T^{+-}_{xyz}(\mathbf k)+T^{+-}_{yzx}(\mathbf k)+T^{+-}_{zxy}(\mathbf k)
=\mathbf r^*_{\mathbf k}\cdot\big[(\nabla_{\mathbf k}-i\boldsymbol l_{\mathbf k})\times\mathbf r_{\mathbf k}\big]
=\mathbf r^*_{\mathbf k}\cdot(\nabla_{\mathbf k}\times\mathbf r_{\mathbf k})
+\boldsymbol l_{\mathbf k}\cdot\boldsymbol\Omega_{\mathbf k}=0 \,,
\end{equation}
where we used Eq.~\eqref{eq:curv_dipole}. The helicity density thus enters the interband torsion together with the intraband contribution $\boldsymbol l_{\mathbf k}\cdot\boldsymbol\Omega_{\mathbf k}$, with the two contributions canceling pointwise [Eq.~\eqref{eq:pointwise}].

The relation between the interband torsion and the fully antisymmetric part of the shift conductivity follows directly from Eq.~\eqref{eq:App:shift}, which for a two-band insulator at positive frequencies gives
\begin{equation}
\widetilde\sigma^{\mu\alpha\beta}(0;\omega,-\omega)
+\widetilde\sigma^{\alpha\beta\mu}(0;\omega,-\omega)
+\widetilde\sigma^{\beta\mu\alpha}(0;\omega,-\omega)
=\frac{i\pi}{2}\int[d\mathbf k]\,
\mathrm{Re}\big[T^{+-}_{\mu\alpha\beta}(\mathbf k)
+T^{+-}_{\alpha\beta\mu}(\mathbf k)
+T^{+-}_{\beta\mu\alpha}(\mathbf k)\big]
\delta(\omega_{+-}-\omega)\,.
\label{eq:shift_torsion}
\end{equation}
The frequency-integrated form of this relation was studied in Ref.~\cite{jankowski_quantized_2024} for real Bloch states.

In conclusion, owing to the vanishing of the interband torsion in complete two-band models [Eq.~\eqref{eq:torsion_r}], the cyclic sum of the circular shift-current components vanishes at every frequency [Eq.~\eqref{eq:shift_torsion}]. Individual components of $\widetilde\sigma$, however, are not determined by the interband torsion alone and need not vanish.

\section{Shift-current identities and atomic-limit scaling}
\label{App_subsec:Symmetry-freq-integrated}

Here we derive the exact relations for the shift and injection currents in complete two-band insulators and the asymptotic scaling of the linear shift current in the atomic limit of the Hopf insulator model, as discussed in Sec.~\ref{sec:results}.

\subsection{Permutation symmetry of the frequency-integrated linear shift current}
\label{App_subsec:integrated_linear_shift}

Here we establish the total permutation symmetry of the frequency-integrated linear shift current discussed in Sec.~\ref{sec:results}, which explains why the $xxz$ and $zxx$ components, despite their distinct frequency-resolved spectra (Fig.~\ref{fig:FigApp4_shift}), coincide upon frequency integration [Fig.~\ref{fig:Fig5_integrated_shift_injection}(a)].

For a two-band Bloch Hamiltonian $h(\mathbf k)=\mathbf d(\mathbf k)\cdot\boldsymbol\sigma$, with both orbitals located at the same position in the unit cell within the diagonal TBA, the gauge-invariant product of the interband transition dipole and its generalized derivative can be expressed entirely in terms of the normalized Bloch vector $\hat{d}=\mathbf d/|\mathbf d|$~\cite{ahn_riemannian_2022}:
\begin{equation}
r^{\beta*}_{\mathbf k}\,r^\alpha_{\mathbf k;\mu}
=\frac14\Big[
\partial_\beta\hat{d}\cdot\partial_\alpha\partial_\mu\hat{d}
-i\,\hat{d}\cdot
\big(\partial_\beta\hat{d}\times
\partial_\alpha\partial_\mu\hat{d}\big)
\Big]\,,
\label{eq:two_band_dipole_product}
\end{equation}
where $r^\alpha_{\mathbf k}=r^\alpha_{cv}$, with $c$ and $v$ denoting the conduction and valence bands, respectively. Substituting this identity into Eq.~\eqref{eq:App:shift} and integrating over positive frequencies gives
\begin{equation}
\int_0^\infty d\omega\,
\overline{\sigma}^{\mu\alpha\beta}(0;\omega,-\omega)
=\frac{\pi e^3}{8\hbar^2}\int[d\mathbf k]\Big[
\hat{d}\cdot
(\partial_\beta\hat{d}\times\partial_\alpha\partial_\mu\hat{d})
+\hat{d}\cdot
(\partial_\alpha\hat{d}\times\partial_\beta\partial_\mu\hat{d})
\Big]\,.
\label{eq:integrated_shift}
\end{equation}
Each term in the brackets is symmetric under exchange of the two indices of the second derivative. Furthermore,
\begin{equation}
\partial_\alpha\big[
\hat{d}\cdot
(\partial_\beta\hat{d}\times\partial_\mu\hat{d})
\big]
=
\hat{d}\cdot
(\partial_\beta\hat{d}\times\partial_\alpha\partial_\mu\hat{d})
-\hat{d}\cdot
(\partial_\mu\hat{d}\times\partial_\alpha\partial_\beta\hat{d})\,,
\end{equation}
where we used the fact that all first derivatives of $\hat{d}$ lie in the plane perpendicular to $\hat{d}$, so their scalar triple product vanishes identically. Since the total derivative integrates to zero over the BZ, the integrals of the two terms on the right-hand side are equal. Together with the symmetry under exchange of the second-derivative indices, this establishes the total permutation symmetry of the frequency-integrated linear shift-current tensor, although its frequency-resolved counterpart is generally only symmetric in $\alpha$ and $\beta$.

\subsection{Circular shift-current sum rule and relation to linear injection}
\label{App_subsec:integrated_circular_shift}

Here we derive the circular shift-current sum rule and the exact identity relating the circular shift current to the linear injection current, given in Eqs.~\eqref{eq:circular_shift_sum_rule} and~\eqref{eq:circular_shift_injection} of the main text. In contrast to the approximate relation for general band structures~\cite{yahyavi_hidden_2026}, both results are exact for complete two-band insulators and make no assumption on the band dispersion.

For a two-band insulator at positive frequencies, Eq.~\eqref{eq:App:shift} gives
\begin{equation}
\widetilde\sigma^{\mu\alpha\beta}(0;\omega,-\omega)
=-\frac{i\pi e^3}{2\hbar^2}\int[d\mathbf k]\,
\mathrm{Re}\!\left[
r^{\alpha*}_{\mathbf k}r^\beta_{\mathbf k;\mu}
-r^{\beta*}_{\mathbf k}r^\alpha_{\mathbf k;\mu}
\right]\delta(\omega_{cv}-\omega)\,.
\label{eq:App:circ2band}
\end{equation}
The real part of Eq.~\eqref{eq:two_band_dipole_product} can be expressed in terms of momentum derivatives of the quantum metric,
$g_{\alpha\beta}=\mathrm{Re}(r^{\alpha*}_{\mathbf k}r^\beta_{\mathbf k})
=\tfrac14\,\partial_\alpha\hat{d}\cdot\partial_\beta\hat{d}$.
Specifically, it coincides with the Christoffel symbol of the first kind associated with this metric,
\begin{equation}
\mathrm{Re}\big[r^{\beta*}_{\mathbf k}r^\alpha_{\mathbf k;\mu}\big]
=\Gamma_{\beta\alpha\mu}
=\tfrac12\big(
\partial_\mu g_{\beta\alpha}
+\partial_\alpha g_{\beta\mu}
-\partial_\beta g_{\alpha\mu}
\big)\,.
\end{equation}
Antisymmetrizing in $\alpha$ and $\beta$ then gives
\begin{equation}
\mathrm{Re}\!\left[
r^{\alpha*}_{\mathbf k}r^\beta_{\mathbf k;\mu}
-r^{\beta*}_{\mathbf k}r^\alpha_{\mathbf k;\mu}
\right]
=\partial_\beta g_{\alpha\mu}-\partial_\alpha g_{\beta\mu}\,.
\end{equation}
Upon frequency integration, the circular shift-current response thus reduces to the BZ integral of total momentum derivatives. Since the quantum metric is periodic, this integral vanishes,
\begin{equation}
\int_0^\infty d\omega\,
\widetilde\sigma^{\mu\alpha\beta}(0;\omega,-\omega)=0\,,
\end{equation}
for each tensor component individually, in any gapped complete two-band model within the position-operator approximation used here.

At fixed frequency, integrating Eq.~\eqref{eq:App:circ2band} by parts and using
$\partial_\beta\delta(\omega_{cv}-\omega)
=-\Delta^\beta_{cv}\partial_\omega\delta(\omega_{cv}-\omega)$ gives
\begin{equation}
\widetilde\sigma^{\mu\alpha\beta}(0;\omega,-\omega)
=-\frac{i\pi e^3}{2\hbar^2}\,\partial_\omega
\int[d\mathbf k]\,
\left(
g_{\alpha\mu}\Delta^\beta_{cv}
-g_{\beta\mu}\Delta^\alpha_{cv}
\right)\delta(\omega_{cv}-\omega)\,.
\end{equation}
Comparing this expression with the linear injection current [Eq.~\eqref{eq:App:inj}],
\begin{equation}
\overline\eta^{\mu\alpha\beta}(0;\omega,-\omega)
=\frac{\pi e^3}{\hbar^2}\int[d\mathbf k]\,
\Delta^\mu_{cv}g_{\alpha\beta}\,
\delta(\omega_{cv}-\omega)\,,
\end{equation}
we obtain the frequency-resolved relation
\begin{equation}
\widetilde\sigma^{\mu\alpha\beta}(0;\omega,-\omega)
=-\frac{i}{2}\frac{\partial}{\partial\omega}
\left(
\overline\eta^{\beta\alpha\mu}(0;\omega,-\omega)
-\overline\eta^{\alpha\beta\mu}(0;\omega,-\omega)
\right)\,,
\end{equation}
where all response tensors are evaluated at $(0;\omega,-\omega)$. This relation further implies that the first frequency moment of the circular shift current is determined by the frequency-integrated linear injection current,
\begin{equation}
\int_0^\infty d\omega\,\omega\,\widetilde\sigma^{\mu\alpha\beta}(0;\omega,-\omega)
=\frac{i}{2}\int_0^\infty d\omega\,
\left(
\overline\eta^{\beta\alpha\mu}(0;\omega,-\omega)
-\overline\eta^{\alpha\beta\mu}(0;\omega,-\omega)
\right)\,.
\end{equation}
For our Hopf insulator model, we verify that these relations  hold numerically as well.

\subsection{Suppression of the linear shift current in the atomic limit}
\label{App_subsec:Power-counting}

Here we derive the $\lambda^{-4}$ decay of the frequency-integrated linear shift current as the Hopf insulator model approaches the atomic limit, as discussed in Sec.~\ref{sec:results}.

For large positive $\lambda$, the ratio of the spinor components in Eq.~\eqref{eq:hopf_map} can be expanded as
\begin{equation}
w=\frac{\eta_1}{\eta_2}
=\frac{w_1}{\lambda}
+\frac{w_1(\cos k_x+\cos k_y+e^{-ik_z})}{\lambda^2}
+\mathcal O(\lambda^{-3})\,,
\end{equation}
where $w_1=i\sin k_x-\sin k_y$. Since the leading term is independent of $k_z$, one has $\partial_{x,y}w=\mathcal O(\lambda^{-1})$ and $\partial_z w=\mathcal O(\lambda^{-2})$. Choosing the eigenstate gauge in which the second component of $|u^+_{\mathbf k}\rangle$ is real and positive, we obtain $r^\alpha=-i\partial_\alpha w^*/(1+|w|^2)$, where $w^*$ denotes the complex conjugate of $w$. To the relevant orders in $\lambda^{-1}$,
$r^{\beta*}r^\alpha_{;\mu}\simeq\partial_\beta w\,\partial_\alpha\partial_\mu w^*$.

The frequency-integrated $zzz$ component thus scales as $\lambda^{-4}$, while the nominal $\lambda^{-3}$ contributions to the $xxz$ and $zxx$ components vanish upon integration over $k_z$. The leading nonvanishing terms in the BZ-integrated products are
\begin{equation}
\int[d\mathbf k]\,r^{z*}r^z_{;z}
=\frac{i}{\lambda^4}+\mathcal O(\lambda^{-5})\,,
\qquad
\int[d\mathbf k]\,r^{x*}r^z_{;x}
=\frac{i}{2\lambda^4}+\mathcal O(\lambda^{-5})\,.
\end{equation}
Using Eq.~\eqref{eq:App:shift} and the permutation symmetry of the frequency-integrated linear shift-current tensor established above, one obtains
\begin{equation}
\frac{\hbar^2}{e^3}\int_0^\infty d\omega\,
\overline\sigma^{zzz}
=-\frac{\pi}{\lambda^4}+\mathcal O(\lambda^{-5})\,,
\qquad
\frac{\hbar^2}{e^3}\int_0^\infty d\omega\,
\overline\sigma^{xxz}
=\frac{\hbar^2}{e^3}\int_0^\infty d\omega\,
\overline\sigma^{zxx}
=-\frac{\pi}{2\lambda^4}+\mathcal O(\lambda^{-5})\,.
\end{equation}

\section{Continuum and lattice models realizing Berry-quadrupole Hopf transitions}
\label{app:quadrupole}

Here we construct continuum and lattice models exhibiting a Berry-quadrupole Hopf transition, and analyze the transformation properties of their nonlinear optical responses, as discussed in Sec.~\ref{sec:discussion}.

Following the spinor representation of Eq.~\eqref{eq:map}, we consider spinors of the form $\eta_{\mathbf q}=(f_1+if_2,f_3+im)^T$, where $f_1$, $f_2$, $f_3$ are real functions of momentum and $m$ is the effective mass. A spinor yielding a Berry quadrupole of $Q_{xy}$ symmetry is given by
\begin{equation}
\eta_{\mathbf q}=
\begin{pmatrix}
\eta_1\\
\eta_2
\end{pmatrix}=
\begin{pmatrix}
q_x^2-q_y^2+iq_z\\
2q_xq_y+im
\end{pmatrix},
\qquad
|\eta_{\mathbf q}|^2=(q_x^2+q_y^2)^2+q_z^2+m^2,
\label{eq:quadrupole}
\end{equation}
with band energies $\varepsilon^\pm_{\mathbf q}=\pm|\eta_{\mathbf q}|^2$. At the gap closing ($m=0$), the radial distribution of the occupied-band Berry curvature $\boldsymbol\Omega_{\mathbf q}=\nabla\times\mathbf A_{\mathbf q}$ is
\begin{equation}
F(\mathbf q)=\mathbf q\cdot\boldsymbol\Omega_{\mathbf q}
=-\frac{8q_xq_y\rho^2(\rho^2+2q_z^2)}
{(\rho^4+q_z^2)^2}, \qquad \rho^2=q_x^2+q_y^2,
\label{eq:quadrupole-flux}
\end{equation}
where, as in Sec.~\ref{sec:discussion}, $\mathbf q$ is measured from the gap-closing point. $F(\mathbf q)$ exhibits four lobes of alternating sign, with vanishing monopole and dipole moments and a nonzero $Q_{xy}$ quadrupole moment. The two lobes with $\operatorname{Re}\eta_2>0$, related by $C_{2z}$, each carry a unit of Berry flux, accounting for $|\Delta\chi|=2$.

\begin{figure}[h]
    \centering
    \includegraphics[width=0.3\linewidth]{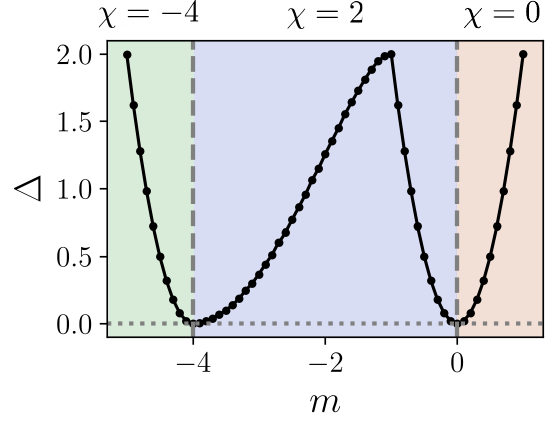}
   \caption{Phase diagram of a lattice Hopf model with a $Q_{xy}$ Berry-quadrupole transition, showing the bulk gap $\Delta$ and Hopf invariant $\chi$ as functions of $m$. Shading colors distinguish regions with different $\chi$.}
    \label{fig:FigApp_quadrupole_PD}
\end{figure}

A lattice realization of this model is obtained by replacing $q_i\to\sin k_i$ and $m\to m+W(\mathbf k)$, where $W(\mathbf k)=\sum_i(1-\cos k_i)^2$ is quartic near $\Gamma$, so that the continuum Hamiltonian around $\Gamma$ is recovered. The phase diagram of the resulting $Q_{xy}$ lattice model, shown in Fig.~\ref{fig:FigApp_quadrupole_PD}, exhibits an additional gap closing at $m=-4$, occurring simultaneously at $(\pi,0,0)$, $(0,\pi,0)$, and $(0,0,\pi)$.

Spinors $\eta_{\mathbf{q}}$ of the same form can realize other quadrupolar components of the cubic point group $O_h$: $Q_{yz}$ and $Q_{zx}$, which together with $Q_{xy}$ transform as the $T_{2g}$ irrep, and $Q_v \propto x^2-y^2$ from $E_g$ (see Table~\ref{tab:quadrupole-models}). The other $E_g$ component, $Q_u \propto 3z^2-r^2$, cannot be realized by spinors of this form. At the gap closing at $\Gamma$ ($m=0$), all four transitions change the Hopf invariant by $|\Delta\chi| = 2$.

For $Q_{xy}$, the twofold rotations about $[110]$ and $[1\bar{1}0]$ are represented by $U_{C_2}=\mathrm{diag}(-1,1)$. On the $C_2$-invariant lines, $\eta_1$ vanishes while $\operatorname{Re}\eta_2=f_3$ does not change sign, so the phase of $\eta_2$ cannot wind and all RTP invariants~\cite{nelson_delicate_2022} remain trivial across the transition. The same holds for the other quadrupole components, with the corresponding $C_2$ axes listed in Table~\ref{tab:quadrupole-models}.

\begin{table}[htbp]
\centering
\caption{Spinors $\eta_{\mathbf{q}}=(f_1+if_2,f_3+im)^T$ realizing Berry-quadrupole Hopf transitions, with $x,y,z$ shorthand for $q_x,q_y,q_z$. The last two columns list the symmetry-allowed tensor components, up to index permutations, of the linear shift (LS), circular injection (CI), circular shift (CS), and linear injection (LI) currents, and of the SHG contributions from imaginary ($\mathrm{SHG}_{\mathrm I}$) and real ($\mathrm{SHG}_{\mathrm R}$) geometric products, grouped by their parity under $m\to-m$.}
\label{tab:quadrupole-models}
\begin{ruledtabular}
\begin{tabular}{lccccccc}
& irrep & $f_1$ & $f_2$ & $f_3$ & $C_2$ axes
& \shortstack{LS, CI, $\mathrm{SHG}_{\mathrm I}$\\(even in $m$)}
& \shortstack{CS, LI, $\mathrm{SHG}_{\mathrm R}$\\(odd in $m$)} \\
\hline
$Q_{xy}$ & $T_{2g}$ & $x^2-y^2$ & $z$ & $2xy$     & $[110],[1\bar{1}0]$ & $zzz,xxz,yyz$ & $xyz$ \\
$Q_{yz}$ & $T_{2g}$ & $y^2-z^2$ & $x$ & $2yz$     & $[011],[01\bar{1}]$ & $xxx,xyy,xzz$ & $xyz$ \\
$Q_{zx}$ & $T_{2g}$ & $z^2-x^2$ & $y$ & $2zx$     & $[101],[\bar{1}01]$ & $yyy,xxy,yzz$ & $xyz$ \\
$Q_{v}$  & $E_{g}$  & $-2xy$    & $z$ & $x^2-y^2$ & $[100],[010]$ & $xyz$ & $xyz$ \\
\end{tabular}
\end{ruledtabular}
\end{table}

For the $Q_{xy}$ model, the two sides of the transition at $\Gamma$ are related by $\mathbf d(\mathbf q;-m)=R_y\mathbf d(M_z\mathbf q;m)$, which, unlike at the Berry-dipole transition, involves an improper pseudospin transformation. More generally, if a diagonal momentum transformation $S$ gives $f_i(S\mathbf q)=\tau_i f_i(\mathbf q)$ with $\tau_1\tau_2\tau_3=-1$, the two sides satisfy Eq.~\eqref{eq:phase_map} with
\begin{equation}
R=\mathrm{diag}(\tau_1\tau_3,-\tau_1,1),
\qquad
\det R=-\tau_3.
\end{equation}

All four models in Table~\ref{tab:quadrupole-models} satisfy $\tau_1\tau_2\tau_3=-1$ under inversion ($\mathbf q\to-\mathbf q$) and under each reflection $M_i$ ($q_i\to-q_i$). For inversion, $\det R=-1$ and $p_S=(-1)^{n_x+n_y+n_z}=-1$ (see Sec.~\ref{sec:discussion}), so the linear shift (LS) and circular injection (CI) currents and the SHG contribution from imaginary geometric products ($\mathrm{SHG}_{\mathrm I}$) are even in $m$, while the circular shift (CS) and linear injection (LI) currents and the SHG contribution from real geometric products ($\mathrm{SHG}_{\mathrm R}$) are odd. Analogous relations hold for each reflection $M_i$, with $p_S=(-1)^{n_i}$. Combined, these constraints allow only the tensor components listed in Table~\ref{tab:quadrupole-models}.

For the $Q_{xy}$ continuum Hamiltonian, Eqs.~\eqref{eq:App:shift} and~\eqref{eq:App:inj} give
\begin{equation}
\overline\sigma^{zxx}(0;\omega,-\omega)
=-\frac{e^3}{\hbar^2}\frac{1}{16m^2}\frac{x-1}{x^3}\Theta(x-1),
\qquad
\overline\eta^{xyz}(0;\omega,-\omega)
=\frac{e^3}{\hbar^2}\frac{\operatorname{sgn}(m)}{6\pi}
\frac{(x-1)^{3/2}}{x^2}\Theta(x-1),
\label{eq:quadrupole-spectra}
\end{equation}
where $x=\omega/(2m^2)$ and $\Theta$ is the Heaviside step function. Consistent with Table~\ref{tab:quadrupole-models}, the linear shift spectrum is even in $m$, whereas the linear injection spectrum is odd.

\section{Additional numerical results}
\label{App:Additional_numerical}

\subsection{Numerical implementation and broadening}
\label{App_subsec:numerical_methods}
In the numerical calculations, we take the zero-temperature limit, $f_n=\Theta(-\varepsilon_n)$, where $\Theta$ is the Heaviside step function, and sample the BZ on a uniform $N_k\times N_k\times N_k$ grid, with good convergence obtained for $N_k=300$ in both gauges. For the shift and injection currents in the LG, the delta functions are approximated by normalized Gaussians with broadening $\eta_0=0.01$. For SHG in the LG and all responses in the VG, we perform the analytic continuation $\omega\to\omega+i\eta_0$, with $\eta_0$ as indicated.

\subsection{Numerical verification of gauge equivalence}
\label{App:Gauge_equivalence}

\begin{figure}[h]
    \centering    \includegraphics[width=\linewidth]{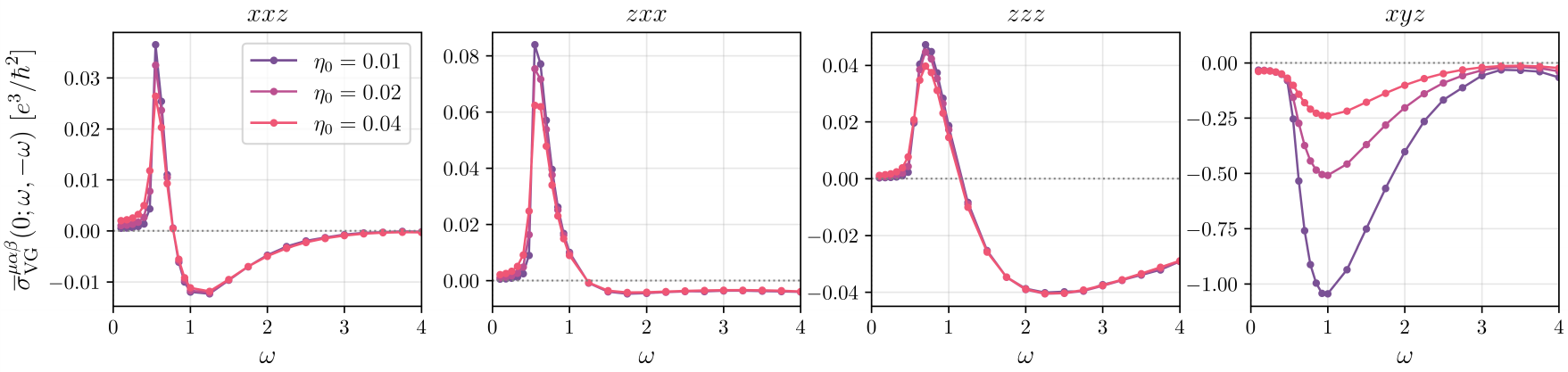}
\caption{Linear dc photoconductivity $\overline{\sigma}^{\mu\alpha\beta}_{\rm VG}(0;\omega,-\omega)$ calculated in the VG for different broadenings $\eta_0$. The VG result contains both the linear shift and the linear injection current [Eq.~\eqref{eq:App:sigmaVG}]; the latter scales as $1/\eta_0$. The calculations are performed for $\lambda=2.5$.}
\label{fig:FigApp1_VG_eta0_dependence}
\end{figure}

While the LG expressions separate the shift and injection currents, the VG dc photoconductivity contains both contributions, which can be distinguished by their dependence on the broadening $\eta_0$. As shown in Fig.~\ref{fig:FigApp1_VG_eta0_dependence}, the linear shift-current components ($xxz$, $zxx$, and $zzz$) approach broadening-independent curves as $\eta_0$ decreases, whereas the linear injection-current component ($xyz$) scales as $1/\eta_0$.

\begin{figure}[h]
    \centering
    \includegraphics[width=\linewidth]{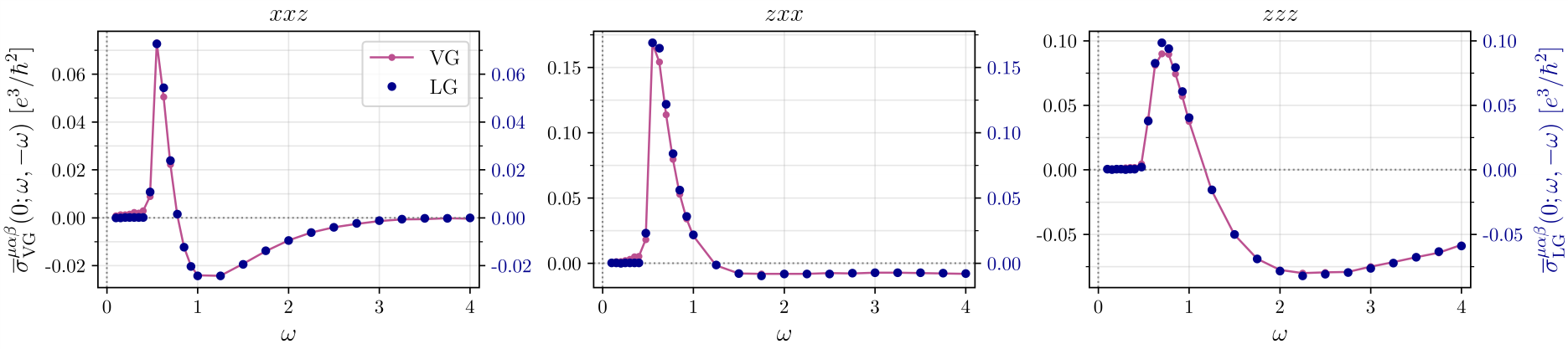}
    \caption{Comparison of the $zzz$, $xxz$, and $zxx$ components of the linear shift-current tensor $\overline{\sigma}^{\mu\alpha\beta}(0;\omega,-\omega)$ computed in the VG and LG for $\lambda=2.5$, using a broadening of $\eta_0=0.01$ in the VG and Gaussian broadening with $\eta_0=0.01$ in the LG.}
\label{fig:FigApp2_VG_LG_comparison}
\end{figure}

\begin{figure}[htbp]
    \centering
    \includegraphics[width=\linewidth]{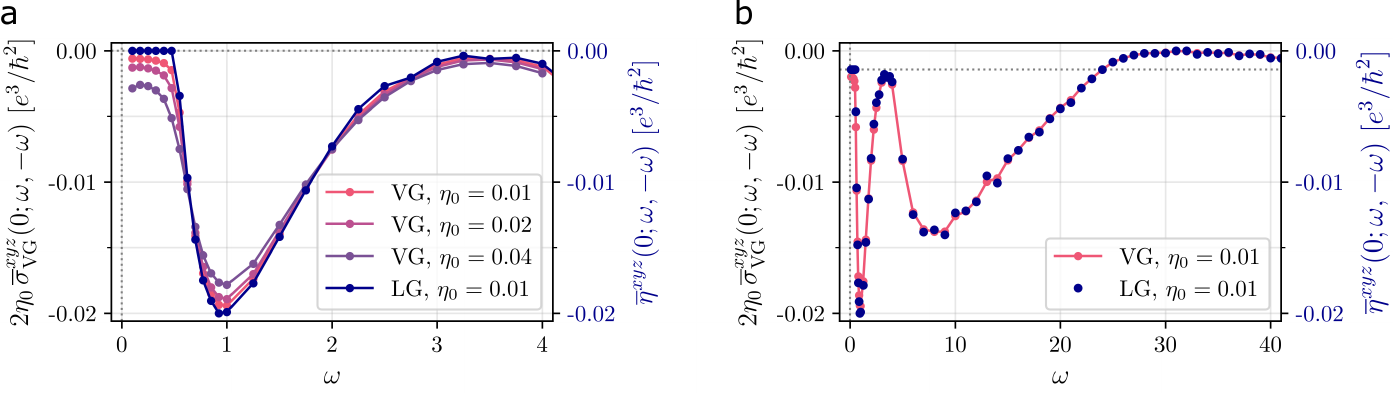}
    \caption{Comparison of the $xyz$ component of the linear injection current computed in the two gauges.
    (a) In the velocity gauge (VG), the $\eta_0$-dependent part of the dc photocurrent, rescaled as $2\eta_0\,\bar{\sigma}^{xyz}_{\rm VG}(0;\omega,-\omega)$ (see also Fig.~\ref{fig:FigApp1_VG_eta0_dependence}(d)), is shown on the left vertical axis for several broadening parameters $\eta_0$. In the length gauge (LG), the injection coefficient $\bar{\eta}^{xyz}(0;\omega,-\omega)$, computed with $\eta_0=0.01$, is shown on the right vertical axis. Both vertical axes have the same scale and are in units of $e^3/\hbar^2$. Calculations are performed for $\lambda=2.5$.
    (b) Same as (a) for $\eta_0=0.01$, over an extended frequency range.}   \label{fig:FigApp3_VG_LG_injection}
\end{figure}

This distinct broadening dependence allows us to compare the two contributions individually in the two gauges. Fig.~\ref{fig:FigApp2_VG_LG_comparison} shows excellent agreement between the LG and VG results for all three linear shift-current components. Similarly, Fig.~\ref{fig:FigApp3_VG_LG_injection} demonstrates gauge equivalence for the linear injection current, where the VG result $2\eta_0\,\overline{\sigma}^{xyz}_{\rm VG}(0;\omega,-\omega)$ is compared with the LG injection coefficient $\overline{\eta}^{xyz}(0;\omega,-\omega)$, following Eq.~\eqref{eq:App:inj-VG}.

\clearpage
\subsection{Shift current}

\begin{figure}[htbp]
    \centering
    \includegraphics[width=0.95\linewidth]{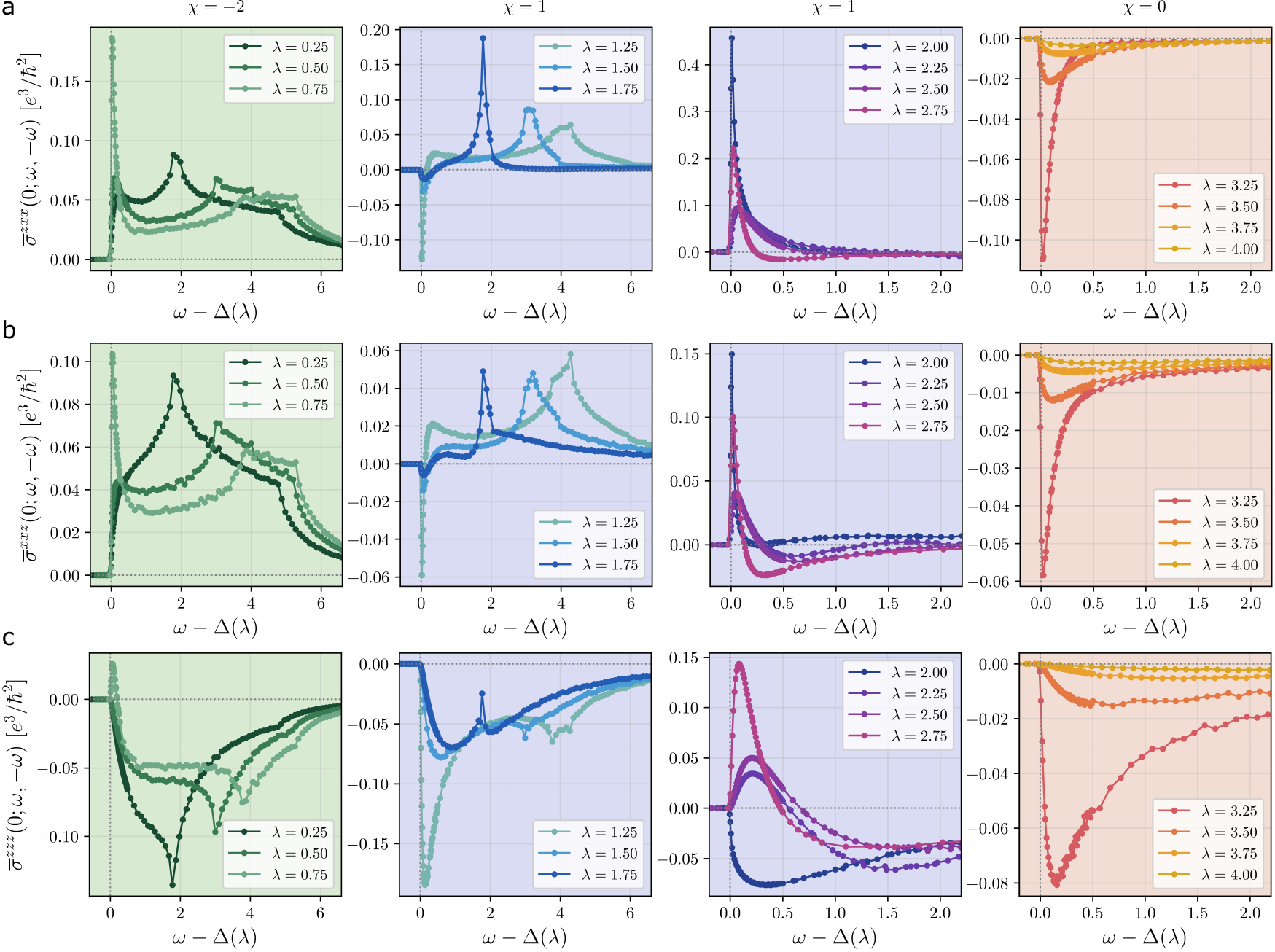}
    \caption{Frequency-resolved linear shift current of the Hopf insulator model: (a) $zzz$, (b) $xxz$, and (c) $zxx$.}
    \label{fig:FigApp4_shift}
\end{figure}

\begin{figure}[htbp]
    \centering
    \includegraphics[width=0.95\linewidth]{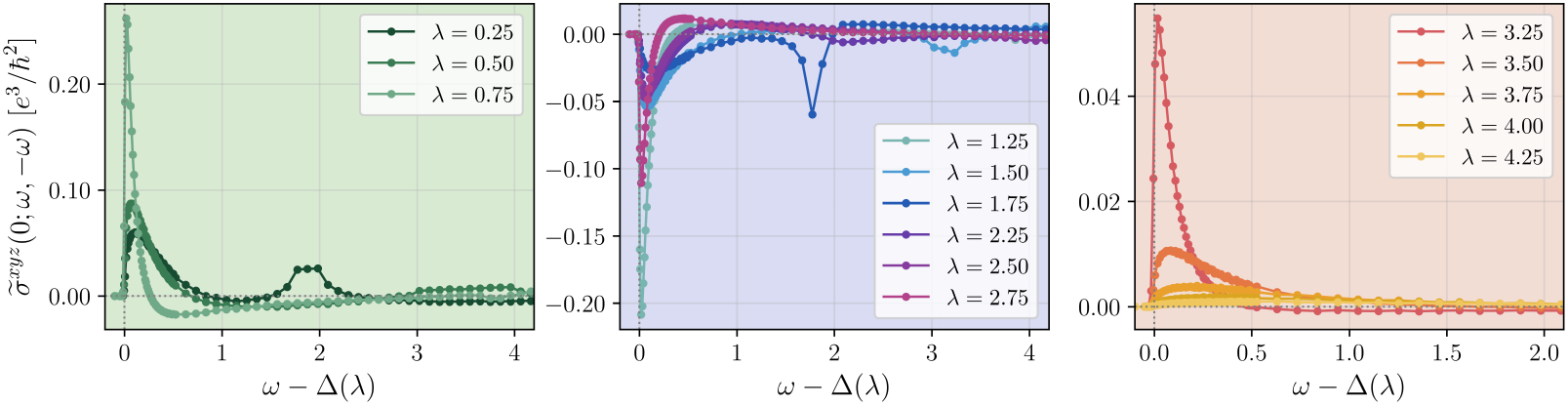}
    \caption{Frequency-resolved $xyz$ component of the circular shift current for several values of $\lambda$. Compared to Fig.~\ref{fig:Fig4_circ_shift_current_xyz}, the horizontal axis spans an extended frequency range.}
    \label{fig:FigApp5_circ_shift}
    \end{figure}

The shift-current response of the Hopf insulator model is shown in Fig.~\ref{fig:FigApp4_shift}. Panels (a--c) show the frequency-resolved components (a) $zzz$, (b) $xxz$, and (c) $zxx$ for several values of $\lambda$. The corresponding frequency-integrated responses are shown in Fig.~\ref{fig:Fig5_integrated_shift_injection}(a). The circular shift current $\widetilde{\sigma}^{xyz}(0;\omega,-\omega)$ is shown over an extended frequency range in Fig.~\ref{fig:FigApp5_circ_shift}. 

\subsection{Injection current}

\begin{figure}[h]
    \centering
    \includegraphics[width=\linewidth]{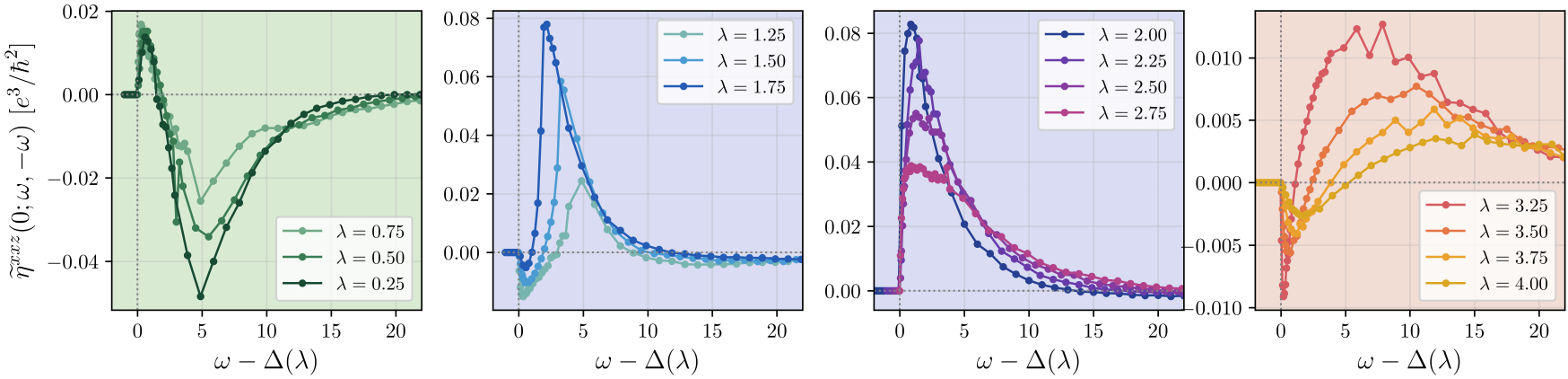}
    \caption{Frequency-resolved $xxz$ component of the circular injection current.}
    \label{fig:Fig6_FigApp6_circ_injection}
\end{figure}

The $xxz$ component of the circular injection current, $\widetilde{\eta}^{\mu\alpha\beta}(0;\omega,-\omega)$, is shown in Fig.~\ref{fig:Fig6_FigApp6_circ_injection}.

\subsection{Scaling collapse of the linear shift current}
\label{App_subsec:shift_collapse}

Near a Berry-dipole transition, the low-energy continuum Hamiltonian gives the interband energy $2(\mathbf q^2+m^2)$, so at fixed rescaled frequency $x=\omega/(2m^2)$ the resonance condition, $\mathbf q^2=m^2(x-1)$, sets the characteristic momentum scale $|m|$. The interband dipole and its generalized derivative then scale as $|m|^{-1}$ and $|m|^{-2}$, while the momentum measure and the resonant delta function contribute $|m|^{3}$ and $|m|^{-2}$, respectively. Combining these factors in Eq.~\eqref{eq:App:shift} gives the $|m|^{-2}$ scaling of the linear shift-current response, which motivates the rescaling below.

Analogously to the linear injection current discussed in Sec.~\ref{sec:results}, we define the rescaled linear shift-current spectra
\begin{equation}
S^{\mu\alpha\beta}(x,\lambda)=
\frac{4c_{\mu\alpha\beta}}{\pi}\,m^2\operatorname{sgn}(m)\,
\frac{\hbar^2}{e^3}\overline\sigma^{\mu\alpha\beta}(0;\omega,-\omega).
\label{S_shift}
\end{equation}
where $c_{zzz}=1$, $c_{xxz}=4$, and $c_{zxx}=2$, as in Ref.~\cite{zhuang_extrinsic_2023}. In the scaling limit, the $zzz$ component approaches the universal function $\mathcal B_2(x)$ [Eq.~\eqref{eq:B2}], while the $xxz$ and $zxx$ components approach $\mathcal B_1'(x)$, where~\cite{zhuang_extrinsic_2023}
\begin{equation}
\mathcal B_1(x)=x\mathcal B_2(x)
=\frac{2(x-1)^{3/2}}{3\pi^2x^2}\Theta(x-1).
\label{B1}
\end{equation}

Upon frequency integration, the divergence of the response amplitudes is compensated by the shrinking frequency scale, $d\omega=2m^2dx$. However, while $\mathcal B_2(x)$ has a finite, nonzero integral, the integral of $\mathcal B_1'(x)$ over the rescaled frequency $x$ vanishes. This explains why only the frequency-integrated $zzz$ component exhibits a discontinuity across the Berry-dipole transitions.

\begin{figure}[htbp]
    \centering
    \includegraphics[width=\linewidth]{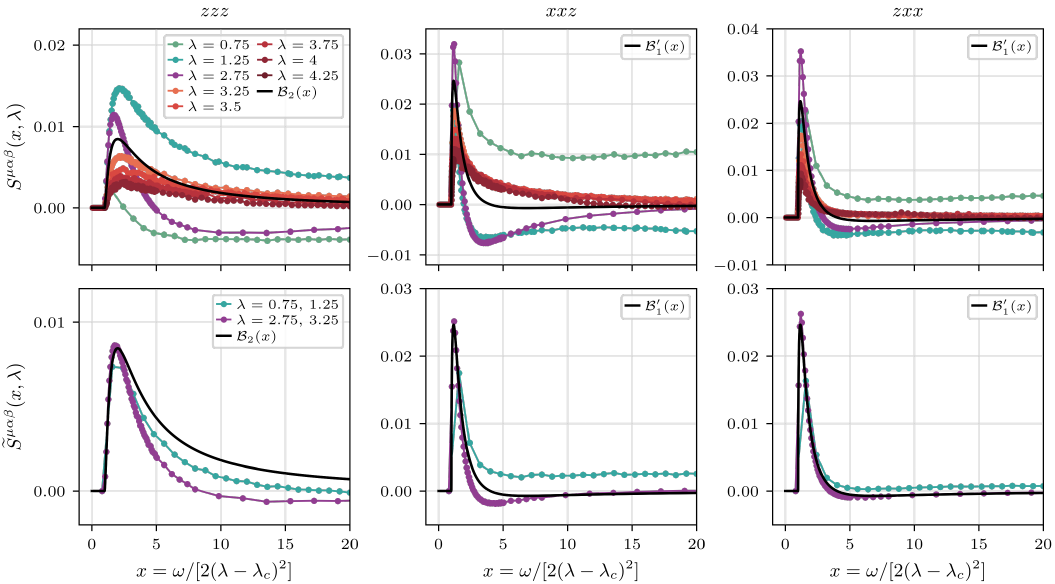}
    \caption{Scaling of the linear shift-current spectra near Berry-dipole transitions for the $zzz$, $xxz$, and $zxx$ tensor components (left to right). Top: rescaled spectra $S^{\mu\alpha\beta}(x,\lambda)$ [Eq.~\eqref{S_shift}]. Bottom: spectra obtained by antisymmetrizing the original shift-current response across each transition, thereby canceling the leading correction to scaling. Black solid lines show the continuum predictions $\mathcal B_2(x)$ for $zzz$ and $\mathcal B_1'(x)$ for $xxz$ and $zxx$.}
    \label{fig:FigApp8_shift_collapse}
\end{figure}

Fig.~\ref{fig:FigApp8_shift_collapse} shows the collapse of the rescaled spectra onto the corresponding universal functions near both transitions. As for the linear injection current, the leading nonuniversal correction to scaling changes sign across the transition. Averaging the rescaled spectra $S(x,\lambda_c+\delta)$ and $S(x,\lambda_c-\delta)$ at fixed $x$ cancels this correction and improves the collapse (bottom row).

\subsection{SHG}

\begin{figure}[h]
    \centering
    \includegraphics[width=\linewidth]{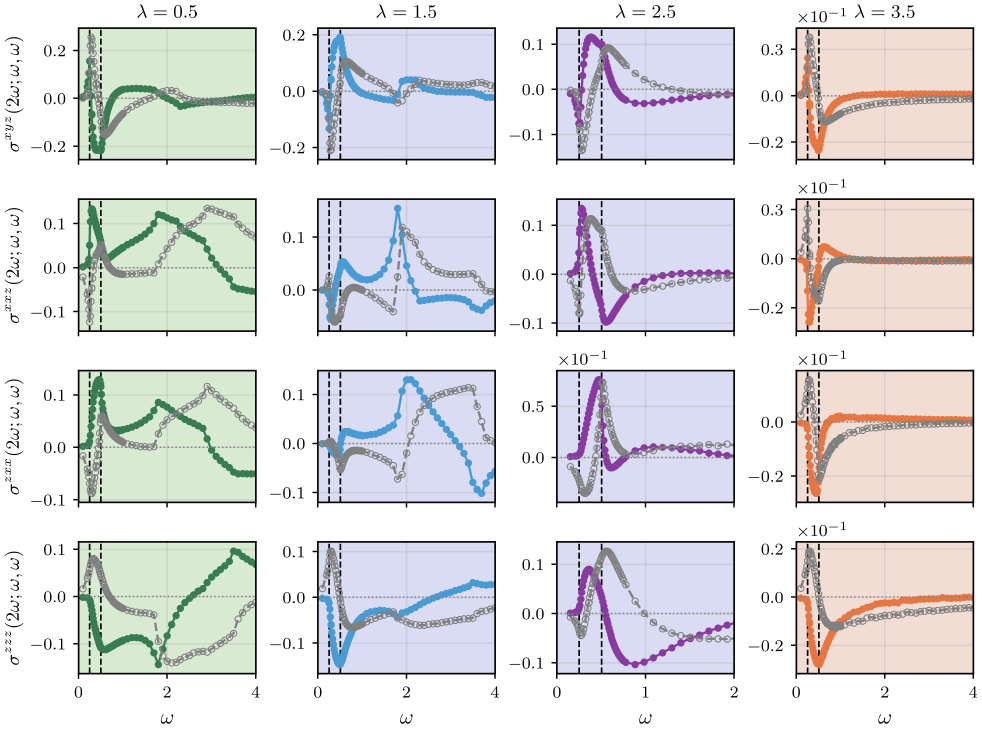}
\caption{Second-harmonic generation (SHG) spectra for the $xyz$, $xxz$, $zxx$, and $zzz$ tensor components (top to bottom) at $\lambda=0.5$, $1.5$, $2.5$, and $3.5$ (left to right). Real and imaginary parts are shown by colored solid and gray dashed curves, respectively, related through generalized Kramers--Kronig relations. Vertical dashed lines mark the one- and two-photon resonance energies, $\omega=\Delta(\lambda)$ and $\omega=\Delta(\lambda)/2$, respectively. The conductivity is expressed in units of $e^3/\hbar^2$.}
\label{fig:FigApp7_shg}    \label{App_fig:FigApp7_shg}
\end{figure}

Second-harmonic generation (SHG) spectra for the $xyz$, $xxz$, $zxx$, and $zzz$ tensor components at $\lambda=0.5$, $1.5$, $2.5$, and $3.5$ are shown in Fig.~\ref{App_fig:FigApp7_shg}. The top row extends the frequency range of the $xyz$ spectra shown in Fig.~\ref{fig:Fig7_shg}(a).

\clearpage
\twocolumngrid
\bibliographystyle{apsrev4-2}
\bibliography{refs_axion_hopf_v2}

\end{document}